\documentclass[print, 
               notlongauthorlist 
              ]{nsr}

\usepackage{wasysym}
\usepackage{amsmath}
\usepackage{graphicx}
\usepackage[colorinlistoftodos]{todonotes}
\usepackage{float}

\volume{3}

\artnum{100905}

\firstpage{1}

\datereceived{22 October 2026} 
\daterevised{3 December 2026}
\dateaccepted{9 December 2026} 
\datepublished{24 December 2026}

\doinum{10.54546/NaturalSciRev.100905}

\copyrightyear{2026}

\author[1]{A. Antoshkin\footnote{Corresponding author e-mail address: \tt antoshkin@jinr.ru}$^{\orcidlink{0000-0003-4437-8673}}$}
\author[1]{N. Anfimov}
\author[1]{O. Samoylov}
\author[1]{A. Sotnikov}

\affil[1]{Joint Institute for Nuclear Reasearch,\\6 Joliot-Curie Str., Dubna, Russian Federation}

\runauth{A. Antoshkin et al.}

\title{Measurements of light yield non-linearity factors in LAB- and mineral oil-based liquid scintillators on JINR test stands}

\usepackage{lineno}

\begin{document}


\maketitle

\begin{abstract}
\noindent

Liquid scintillators are widely used in scientific experiments, where an accurate description of their light response is essential for energy reconstruction and particle identification. We report measurements of two effects that determine the non-linear light response of liquid scintillators: Birks quenching for recoil protons and the contribution of Cherenkov radiation to the total light output. Measurements were performed using a LAB (Linear Alkyl Benzene) based scintillator and a mineral-oil-based scintillator of the type used in the NOvA experiment detectors~\cite{novatdr,novascint}. For the measurement of the Birks constant, recoil protons with kinetic energies of approximately 1–6 MeV were selected using the time-of-flight technique with a Pu–Be neutron source. The light response was converted to an electron-equivalent energy using $\gamma$-ray calibration data, and the Birks constant was determined by numerical integration of the proton stopping power, with a correction for the chemical composition of the scintillator. The resulting Birks constants are $(0.80 \pm 0.03) \times 10^{-2}$ g/(MeV$\cdot$cm$^2$) for the LAB scintillator and $(1.13 \pm 0.04) \times 10^{-2}$ g/(MeV$\cdot$cm$^2$) for the mineral-oil-based scintillator. A complementary analysis using the NOvA simulation chain gives $(1.155 \pm 0.065) \times 10^{-2}$ g/(MeV$\cdot$cm$^2$) for the latter~\cite{JINR_stand_measurements}. The Cherenkov contribution was measured using Compton-scattered electrons with kinetic energies below and above the Cherenkov thresholds. After applying corrections for temperature, the Earth's magnetic field, PMT non-linearity, and the angular offset of the apparatus, the change in the response slope at the Cherenkov threshold was measured to be $(6.7 \pm 1.8)\%$ for the mineral-oil-based scintillator and $(5.0 \pm 1.4)\%$ for the LAB scintillator. These measurements provide an experimental characterization of two important components of the low-energy response of liquid scintillators.

\end{abstract}


\section{Introduction}
Liquid scintillators are used as active media in a wide range of scientific experiments. Their light output depends not only on the deposited energy but also on the type and velocity of the charged particle. A quantitative description of these effects is therefore required for reliable energy reconstruction and particle identification.

\begin{table}
{
\setlength{\tabcolsep}{9pt}
\caption{Main liquid scintillator properties crucial for this analysis.}\begin{center}
\begin{tabular}{c c c}
\hline
\hline 
Property & LAB scintillator & NOvA scintillator \\
\hline 
Composition & $C_{6}H_{5}C_{n}H_{2n+1}$, n = 10 - 16 & Mineral oil with $M_C \sim 85.5\%$, $M_H \sim 14,5 \%$\\
\hline
Density & 0.86–0.87 g/cm³ & 0.853 g/cm³\\
\hline
Refractive index & 1.48 -1.50~\cite{LAB_RENO, LAB_JUNO} & 1.47~\cite{NIST_mineral_oil} \\
\hline \hline
\end{tabular}
\end{center}
\label{tab:limits}
}
\end{table}

\subsection{Birks Law}
One important source of non-linearity is ionization quenching, which is commonly described by Birks' law~\cite{Birks,Birks_pergamon_press,Scintillation_counters}. For a charged particle traversing a scintillator, the differential scintillation yield can be expressed as:
\begin{equation}\label{birks_law} 
\frac{dL}{dx} = \frac{A\frac{dE}{dx}}{1 + k_B\frac{dE}{dx}} 
\end{equation} 
where \(L\) is the scintillation light output, \(E\) is the deposited energy, \(A\) is a normalization constant, and \(k_B\) is the Birks constant. The value of \(k_B\) depends on the composition of the scintillator and is commonly determined from measurements of the light response to charged particles with different stopping powers.

\subsection{Cherenkov light}
A second contribution to the non-linearity of observed optical signal is the Cherenkov radiation. A charged particle emits Cherenkov photons when its velocity exceeds the phase velocity of light in the medium, i.e., when $\beta n > 1$. In a liquid scintillator, the Cherenkov component can modify the observed light yield of electrons above the threshold and can therefore affect the energy response and its linearity.

In this work, we investigate both effects for two liquid scintillators: a LAB-based scintillator and a mineral-oil-based scintillator of the type used in the NOvA experiment detectors. The Birks constant is determined from the response to recoil protons selected by using the neutron time-of-flight technique. The Cherenkov contribution is studied independently using Compton scattering of $^{137}\mathrm{Cs}$ $\gamma$-rays to produce electrons with controlled kinetic energies. The two measurements use dedicated JINR test stands and complementary analysis procedures.

\section{Measurement of the Birks constant} \label{sec_Birks_methods}
This section provides an overview of the apparatus, as well as the data-taking and analysis procedures used for the Birks constant measurement.

\subsection{The apparatus}

\begin{figure}[H]
\begin{center}
\includegraphics[width=0.80\linewidth]{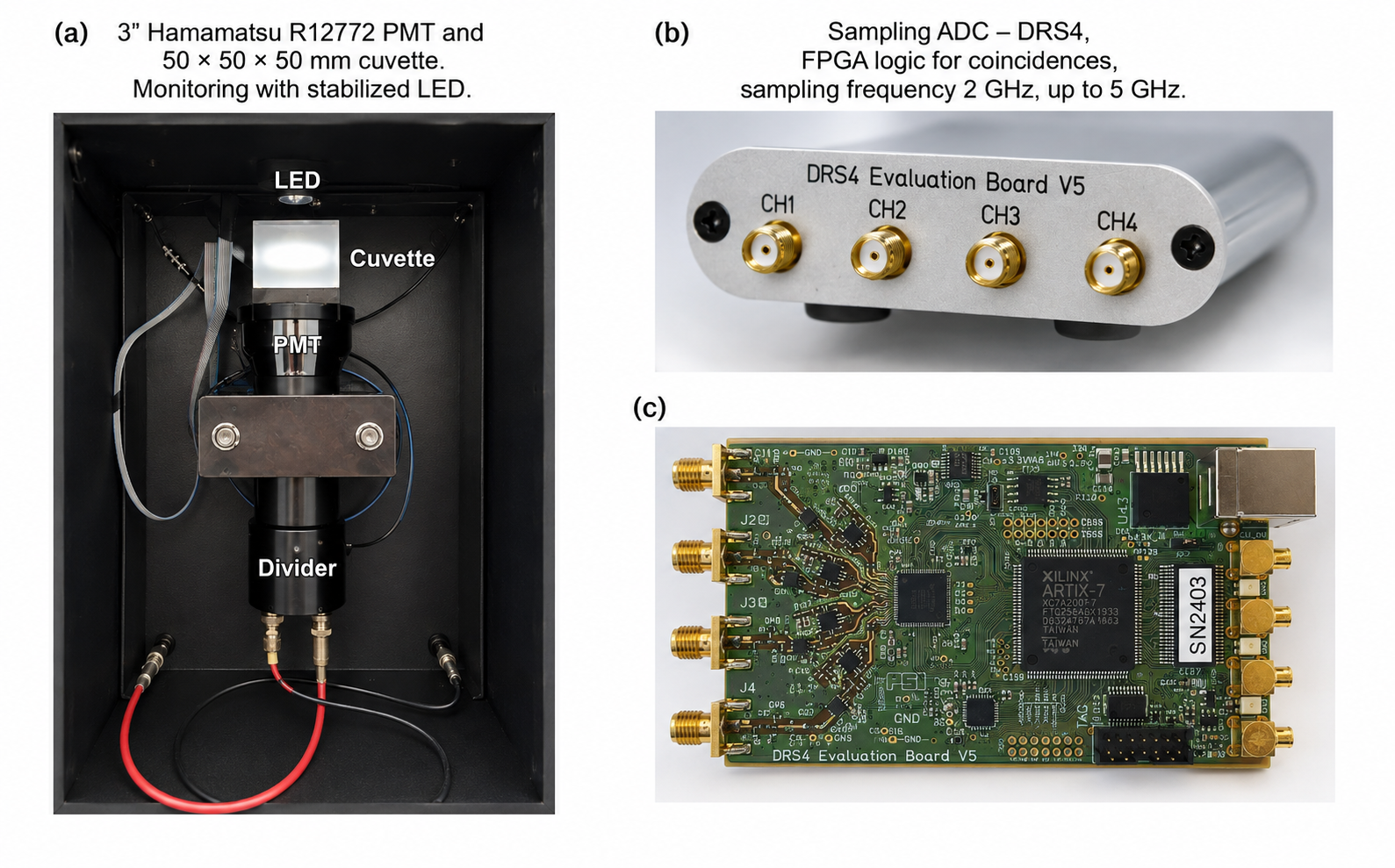}
\caption{Light-tight box and DRS4 digitizer.}
\label{nb}
\end{center}
\end{figure}

\begin{figure}[H]
\begin{center}
\includegraphics[width=0.80\linewidth]{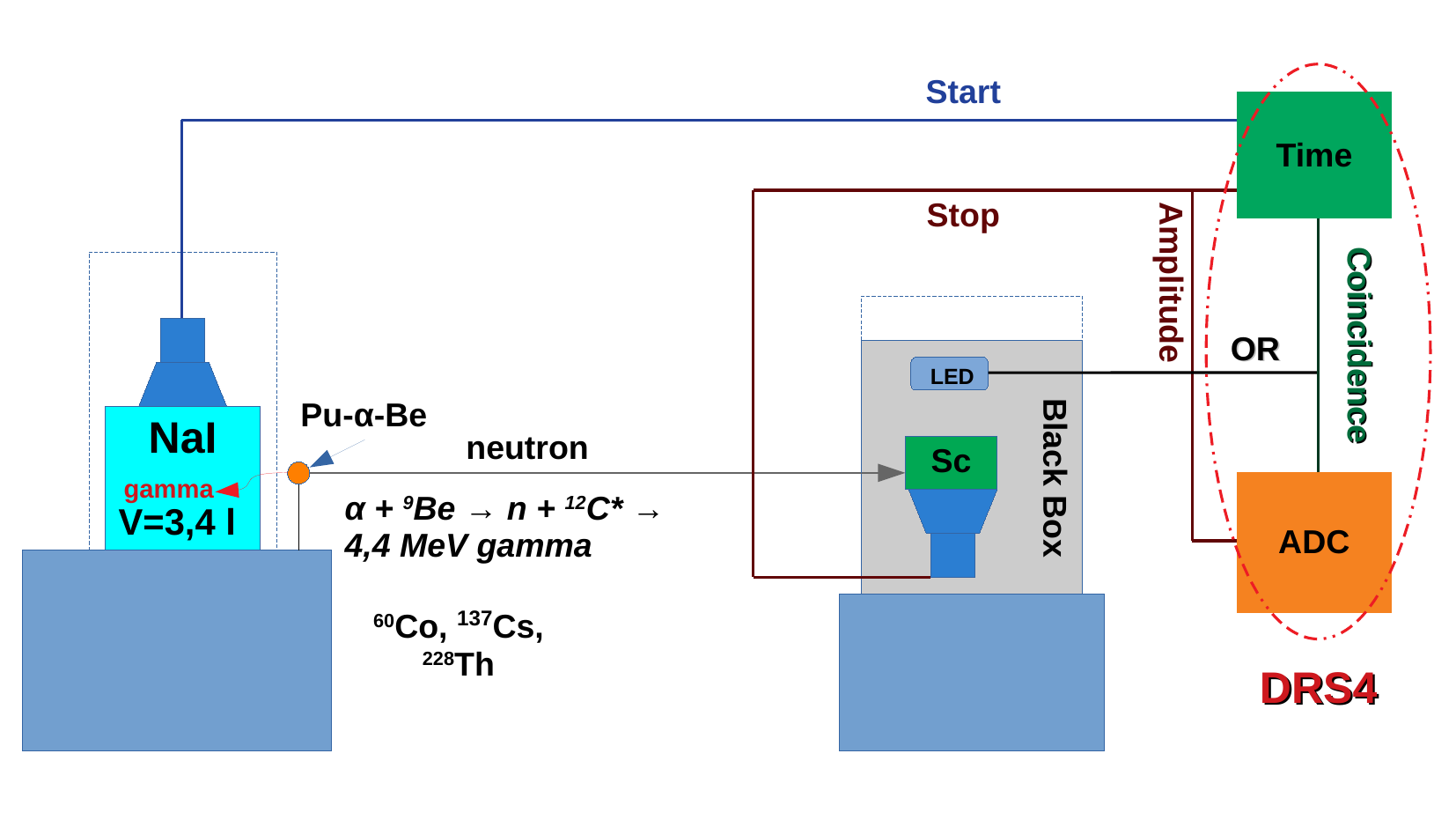}
\caption{Schematic illustration of the data selection principle.}
\label{sp}
\end{center}
\end{figure}

The experimental setup for the Birks constant measurement consists of a liquid-scintillator cell coupled to a 3-inch Hamamatsu R12772 photomultiplier tube (PMT), a NaI detector used to identify the 4.43 MeV $\gamma$-ray from the Pu–Be neutron source, and a fast waveform digitizer (see Fig.~\ref{nb} and~\ref{sp}). The liquid scintillator was contained in a 50 × 50 × 50 mm³ optical cuvette inside a light-tight box. A stabilized LED was used to monitor the PMT response. The distance between the NaI detector and the scintillator was 1.6 m.

The Pu–Be source provides a continuous neutron spectrum. Neutron–proton elastic scattering in the liquid scintillator produces recoil protons whose kinetic energies are determined from the neutron time of flight. The NaI detector provides the start signal through the detection of the 4.44 MeV $\gamma$-ray emitted in the reaction
\begin{equation}
\alpha+{}^{9}\mathrm{Be}\rightarrow{}^{13}\mathrm{C}^{*}
\rightarrow n+{}^{12}\mathrm{C}^{*}
\rightarrow n+{}^{12}\mathrm{C}+\gamma,
\end{equation}
while the liquid-scintillator signal provides the stop signal (see Fig.~\ref{sp}).

\subsection{Data acquisition and event selection}

Three waveform channels were recorded: the NaI signal, the stabilized LED monitoring signal, and the liquid-scintillator signal. Events were selected using coincidences between the NaI and liquid-scintillator signals for neutron measurements and between the LED and liquid-scintillator signals for monitoring.

\begin{figure}[ht]
\centering 
\includegraphics[width=\textwidth]{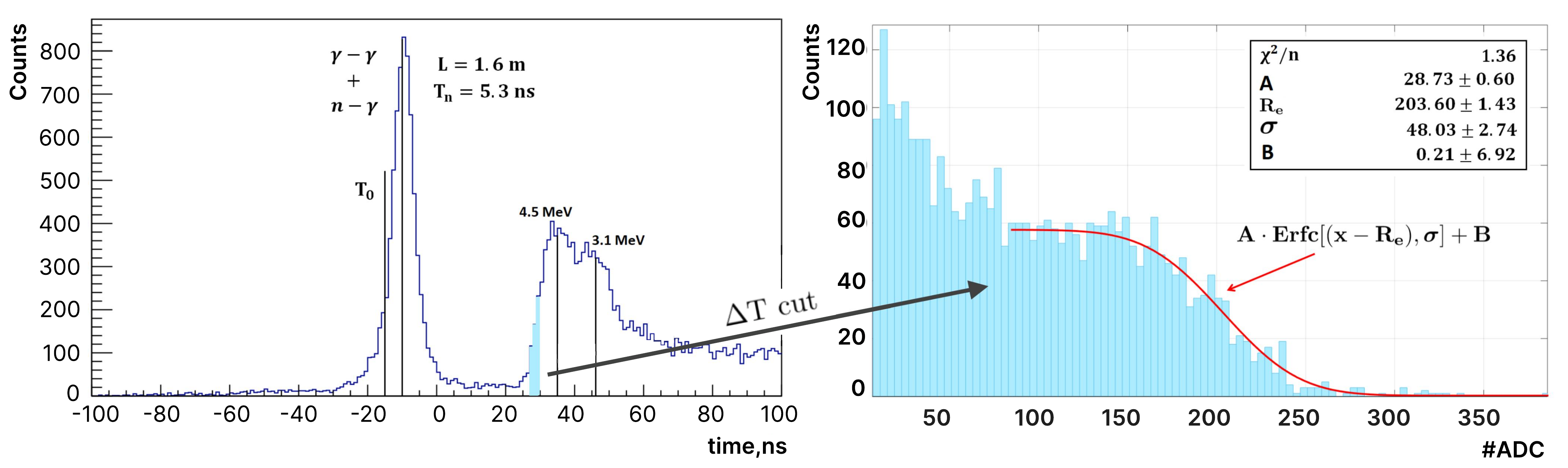}

\caption{\label{fig:TOF} Left - Timing histogram for NaI and the cuvette coincidences for n and $\gamma$ particles from PuBe source: the slice cutting neutrons of 6 MeV energy. Right - recoil proton spectrum: the edge corresponds to the maximum transferred energy (6 MeV) from the neutrons.}
\end{figure}

The neutron flight path was 1.6 m. The selected time-of-flight interval of approximately 46–120 ns corresponds to neutron energies of about 1–6 MeV (see Fig.~\ref{fig:TOF}). The neutron kinetic energy was calculated from the time of flight and the detector distance. The light output of the liquid scintillator was determined from the integrated waveform charge.

\begin{figure}[ht]
\begin{center}
\includegraphics[width=0.9\linewidth]{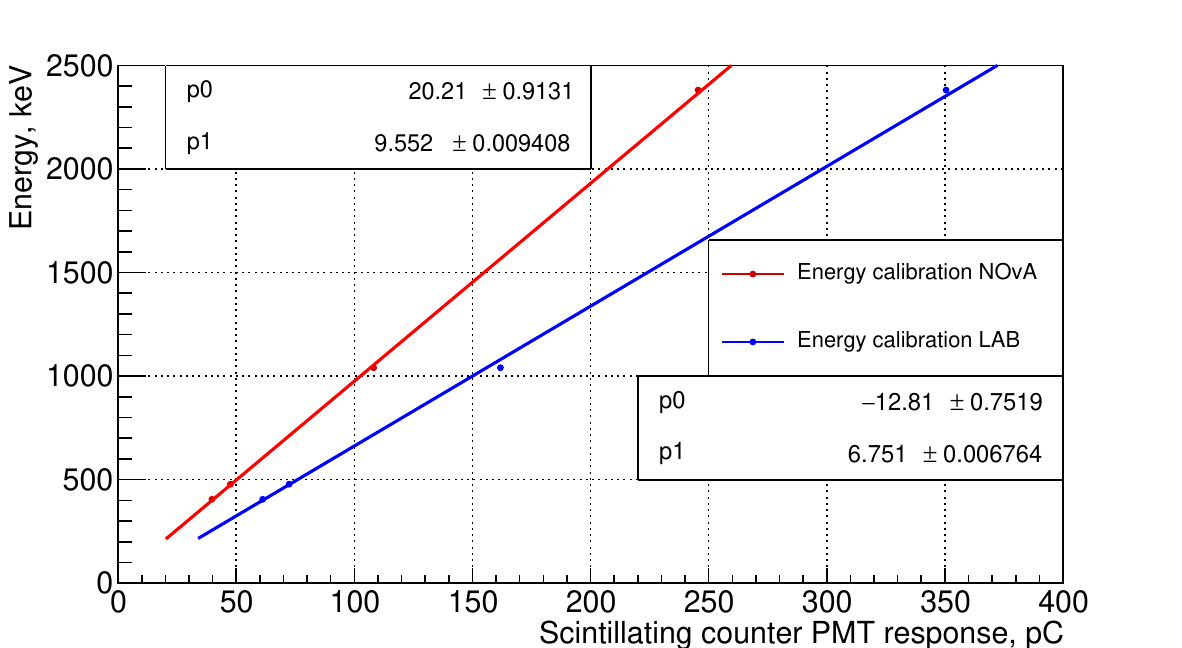}
\caption{Energy calibration results.}
\label{ec}
\end{center}
\end{figure}

The energy scale was calibrated using $^{60}\mathrm{Co}$, $^{137}\mathrm{Cs}$, and $^{228}\mathrm{Th}$ sources, taking the positions of their Compton edges as calibration points. The measured Compton-edge positions were approximately 478 keV for $^{137}\mathrm{Cs}$, 1041 keV for $^{60}\mathrm{Co}$, and 405 keV and 2381 keV for $^{228}\mathrm{Th}$ (see Fig.~\ref{ec}). Below, we describe the calibration procedure, including how the Compton-edge positions and their uncertainties were determined, and examine the potential impact of electron quenching on the energy calibration.

Gamma and recoil proton spectra were fitted with the complementary error function ($\operatorname{erfc}$) within a $\pm 2\sigma$ range. This function was chosen because it accurately describes the convolution of a sharp Compton edge with the detector resolution. The parameter $C_e$ (see, for example, Fig.~\ref{fig:TOF} and Fig.~\ref{fig:birks}, left) determines the Compton edge position with high precision, which is why the uncertainties in Figs.~\ref{ec} and~\ref{result_protons} are smaller than the marker sizes.

\subsubsection{Zero time determination and uncertainties}

Accurate determination of the neutron time of flight requires a correction for fixed delays in the cables and electronics. We determined the zero-time offset using nearly simultaneous $\gamma's$ from a $^{60}Co$ source positioned approximately midway between the detectors. The signal time was determined from the threshold crossing after applying a five-point moving average to the waveform. The integration gate was optimized simultaneously.

\begin{figure}[H]
\begin{center}
\includegraphics[width=0.9\linewidth]{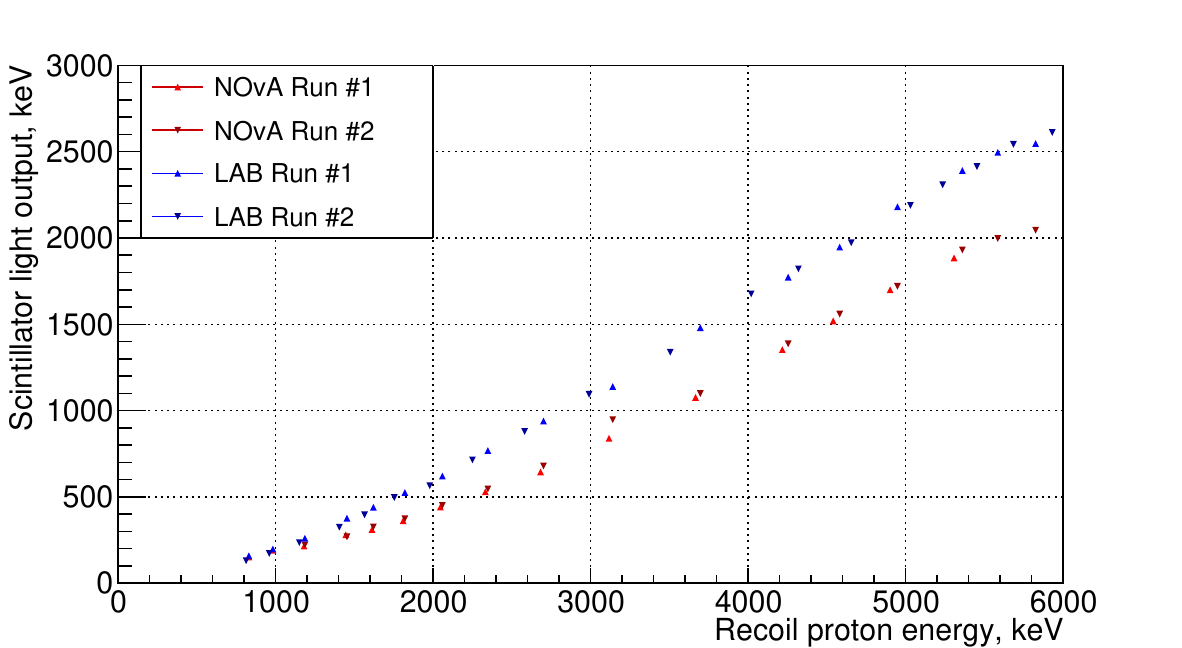}
\caption{Recoil proton energy vs Scintillator response for LAB and NOvA scintillators. Repeatability of the results points for different data runs is very well.}
\label{result_protons}
\end{center}
\end{figure}

The timing algorithm was validated using calibration delay cables of 2, 4, and 8 ns. The minimum width of the timing distribution was approximately 1.8 ns. The main systematic effects in the Birks measurement arise from the source-detector positioning, the selected neutron-energy interval, the zero-time determination, the position of the recoil-proton edge, and the analysis parameters. Two independent data runs were taken for each scintillator (see Fig.~\ref{result_protons}). The resulting total uncertainty was approximately 4–5\% (see Fig.~\ref{comp}).

\section{Determination of the Birks constant}
\subsection{Birks constant evaluation with average dE/dx} \label{sec_3}
General Birks formula is: 
\begin{equation}
    \frac{dL}{dx} = \frac{S\times\frac{dE}{dx}}{1~+~k_B\frac{dE}{dx}}
\end{equation} \\
where \textbf{L} is a light yield, \textbf{E} is a proton energy, \textbf{S} is a scintillator efficiency (in our case \textbf{S}=1 because we make our calculations in terms of electron–equivalent energy), \textbf{dE/dx} is a energy loss, \textbf{$k_B$} is a Birks coefficient. 

We made several assumptions:
\begin{itemize}
\item $\frac{dE}{dx} \approx \frac{E}{\Delta x}, $ where $\Delta x$ is a stopping range – we got it from \href{https://physics.nist.gov/PhysRefData/Star/Text/PSTAR.html}{PSTAR}~\cite{PSTAR} tables.
\item $\frac{dL}{dx}\times\Delta x \approx L$
\end{itemize}

With these assumptions general Birks formula turns into:
\begin{equation}
    k_B = \frac{E - L}{L\times \frac{E}{\Delta x}}
\end{equation}

This approximation was found to be insufficiently accurate and we therefore used a numerical integration of Birks' law.

\subsection{Birks constant evaluation using dE/dx numerical integration} \label{sec_3_1}
\begin{itemize}
\item We used 4000 steps for numerical integration.
\item We obtained $\frac{dE}{dx}$ from \href{https://physics.nist.gov/PhysRefData/Star/Text/PSTAR.html}{PSTAR} table (for toluene).
\item $\delta x_{i}$ is equal to \textbf{CSDA} from \href{https://physics.nist.gov/PhysRefData/Star/Text/PSTAR.html}{PSTAR} table divided by number of steps.
\item $\delta E_{i}$ is equal to energy loss on every step.
\item 
\begin{equation} L = \sum\frac{\delta E_{i}}{1~+~k_B\frac{\delta E_{i}}{\delta x_{i}}}
\end{equation} we calculated this sum \textbf{without} and \textbf{with $k_B$}. In the first case we did it to check that $L$ is equal to primary energy, in the second one we tried to find optimal \textbf{$k_B$} value that gives a good match with real measurement results.
\end{itemize}

With these assumptions we calculated \textbf{$k_{B}$} for all energy points for LAB- and mineral oil-based liquid scintillators and made a constant fit.

\section{Birks constant measurement results} \label{sec_4}

We performed a measurement of the light yield (for Birks coefficient extraction) for recoil protons using a Pu-Be neutron source. 

\begin{figure}[ht]
\begin{center}
\includegraphics[width=0.9\linewidth]{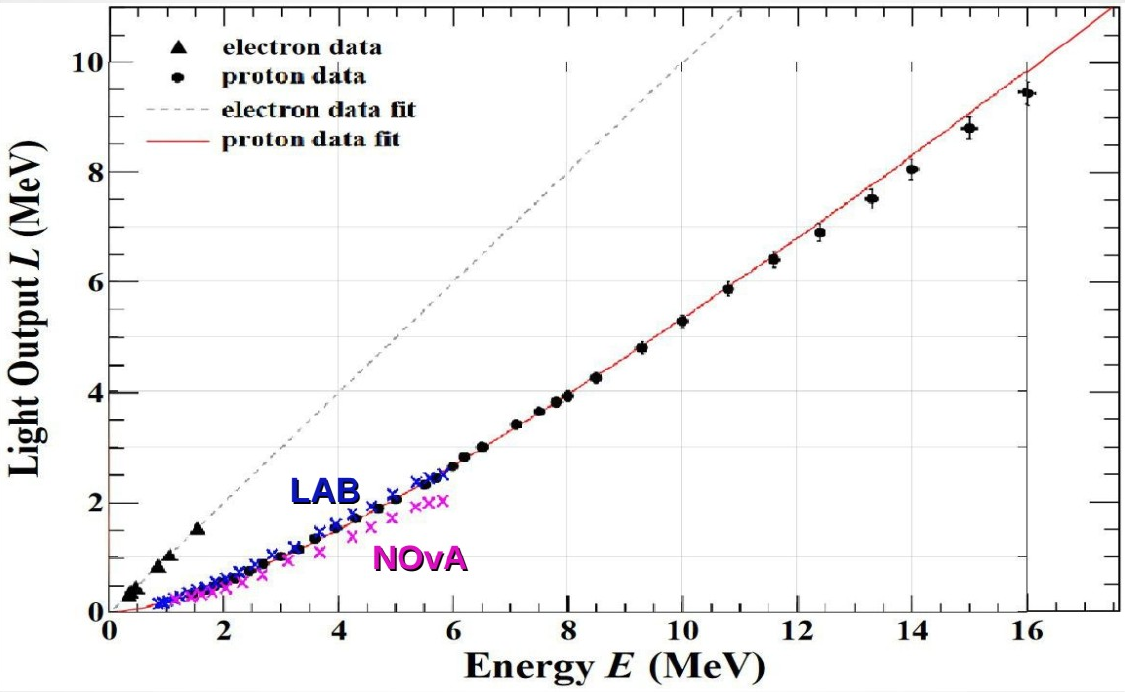}
\caption{Comparison between \href{https://arxiv.org/pdf/1301.6403v3.pdf} {published} LAB scintillator (black dots) measurement and our ones. Our LAB scintillator is presented by \textcolor{blue}{blue} dots and NOvA one is presented by \textcolor{purple}{purple} ones.}
\label{comp}
\end{center}
\end{figure}

We adopted specific way of Birks coefficient evaluation using numerical integration $\frac{dE}{dx}$ and obtained values for different liquid scintillators. First the method was validated against the published LAB data~(see~Fig.~\ref{comp} and~\cite{German_LAB_article})
for which the reconstructed Birks constant agrees with the published value within the quoted uncertainties.

The method described in subsection~\ref{sec_3_1} estimates the following values of the Birks constant:
\begin{itemize}
\item 0.0104±0.0006 $\frac{cm}{MeV}$ for
published LAB scintillator.
\item 0.0096±0.0002 and 0.0099±0.0002 $\frac{cm}{MeV}$ for
our LAB scintillator.
\item 0.0144±0.0003 and 0.0140±0.0003 $\frac{cm}{MeV}$ for
NOvA scintillator.
\item[] Or, in other units:
\item 0.0091±0.0005 $\frac{g}{MeV \cdot cm^2}$ for
published LAB scintillator.
\item 0.0083±0.0002 and 0.0086±0.0002 $\frac{g}{MeV \cdot cm^2}$ for
our LAB scintillator.
\item 0.0125±0.0003 and 0.0121±0.0002 $\frac{g}{MeV \cdot cm^2}$ for
NOvA scintillator.
\end{itemize}

The published result for the LAB scintillator is 0.0098±0.0003 $\frac{cm}{MeV}$.

Our method showed the reasonable values but we had to implement one additional correction according to the chemical composition of our substances. We made all our calculations using toluene from PSTAR table but the NOvA and LAB scintillators are not the toluene.

\subsection{Chemical composition corrections}
The NOvA scintillator is a solution based on mineral oil with mass indexes for Carbon $M_C \sim 85.5\%$, Hydrogen $M_H \sim 14,5 \%$ and negligible for all other contributions. $dE/dr$ for our scintillator could be found as
 
 \begin{equation}
\left. \frac{dE}{dr} \right|_{M_C M_H} = \frac{Ar(C) \cdot M_C \cdot \left. \frac{dE}{dr} \right|_C + Ar(H) \cdot M_H \cdot \left. \frac{dE}{dr}\right|_H}{Ar(C) \cdot M_C + Ar(H) \cdot M_H },
\end{equation}
where Ar(C), Ar(H) - molar masses for Carbon and Hydrogen, $dE/dr|C$ and  $dE/dr|H$ - energy loss for protons in pure Carbon and Hydrogen media. 

For the LAB scintillator we have the following chemical formula
\begin{equation}
    C_{6}H_{5}R
\end{equation}
where $R = C_{n}H_{2n+1}$, n = 10 - 16.

After numerical integration and chemical composition corrections Birks constant for the LAB scintillator, studied in~\cite{German_LAB_article} was found to be

    \begin{equation}
     k_B = (0.84 \pm 0.06)\cdot 10^{-2}  \left [\frac{g}{MeV\cdot cm^2}\right].  \nonumber
 \end{equation}

After numerical integration and chemical composition corrections Birks constant for our LAB scintillator was found as

    \begin{equation}
     k_B = (0.80 \pm 0.03)\cdot 10^{-2}  \left [\frac{g}{MeV\cdot cm^2}\right].  \nonumber
 \end{equation}  

 and for the NOvA scintillator:
 
   \begin{equation}
     k_B = (1.13 \pm 0.04)\cdot 10^{-2}  \left [\frac{g}{MeV\cdot cm^2}\right].  \nonumber
 \end{equation}  
 
\begin{figure}[ht]
\centering 
\includegraphics[width=1\textwidth]{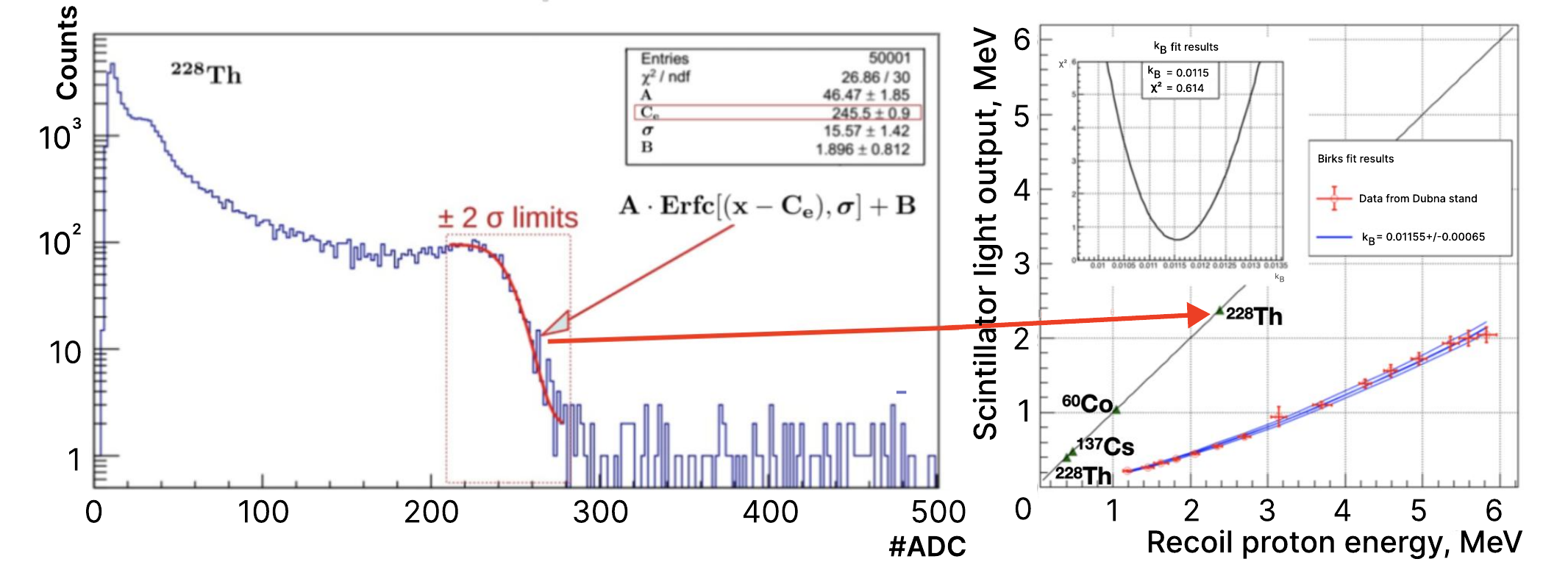}

\caption{\label{fig:birks} Measurement of the NOvA scintillator parameters. Left - example of a calibration $\gamma$-spectrum. The Compton edge is used as a reference energy. Right -  Calibration curve ($\gamma$): linear fit is the black solid line and points are 405~kev($^{228}$Th), 477~keV($^{137}$Cs), 1041~keV(average energy of two lines $^{60}$Co), 2381keV~($^{228}$Th); scintillator response on recoil protons: red markers - experimental data, blue solid lines - MC fit with  1$\sigma$ confidence intervals.}
\end{figure}

 Finally, data were analyzed by using NOvA simulation software which used deposited energies based on GEANT and a custom simulation for light output (see~\cite{JINR_stand_measurements} and Fig.~\ref{fig:birks}~right blue solid lines). And the Birks constant: 
   \begin{equation}
     k_B = (1.155 \pm 0.065)\cdot 10^{-2}  \left [\frac{g}{MeV\cdot cm^2}\right].  \nonumber
 \end{equation} 

The results were found to be in good agreement with each other. This validated the full chain of the NOvA simulation software. 

\newpage

\section{Measurement of the Cherenkov-light contribution} \label{sec_Cherenkov_methods}
This section provides an overview of the apparatus along with the data taking and analysis procedures of the Cherenkov light impact measurement.
\subsection{The apparatus}

\begin{figure}[h]
\minipage{0.49\textwidth}
\includegraphics[width=0.95\linewidth]{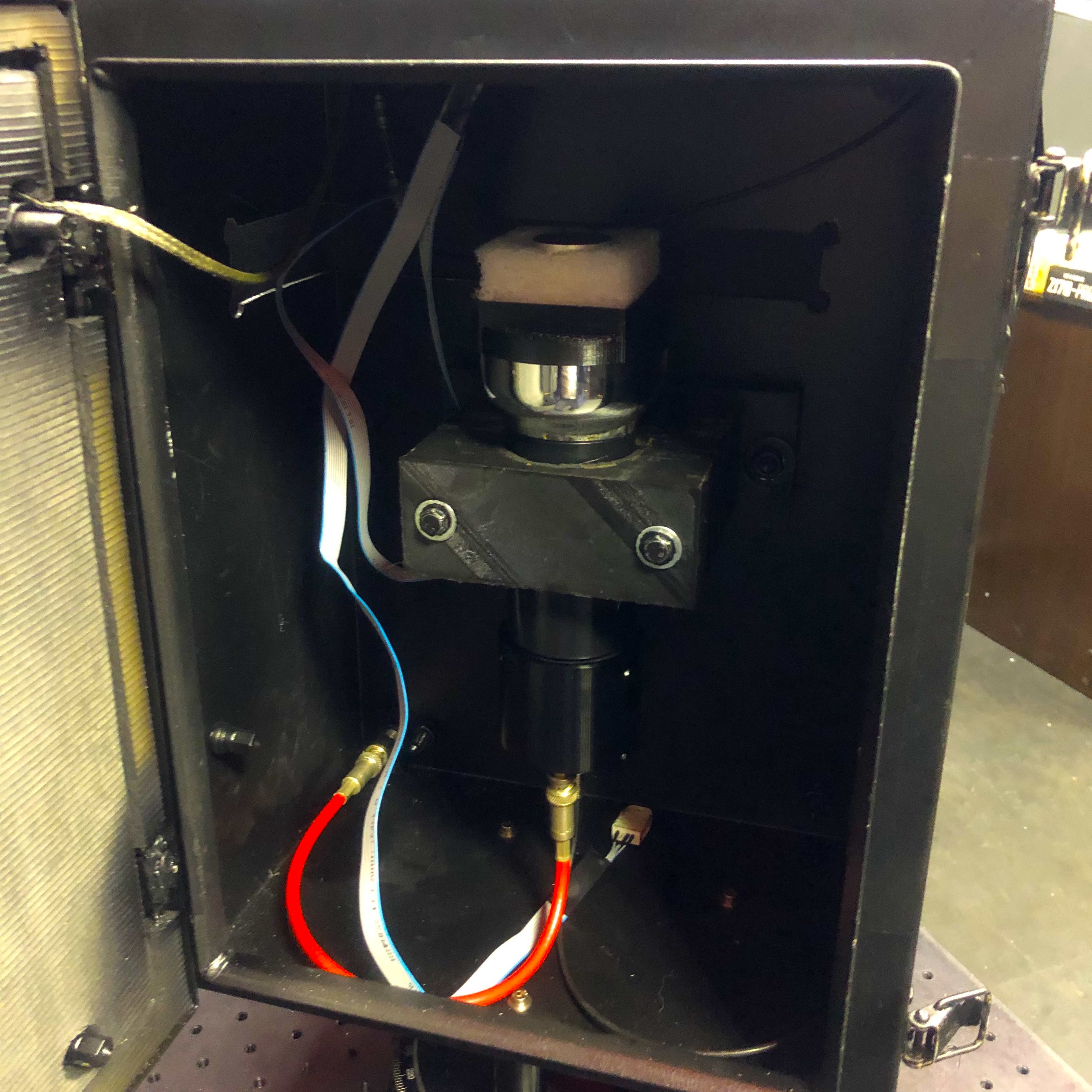}
\caption{The Black Box.}
\label{BlackBox}
\endminipage\hfill
\minipage{0.49\textwidth}
\includegraphics[width=0.95\linewidth]{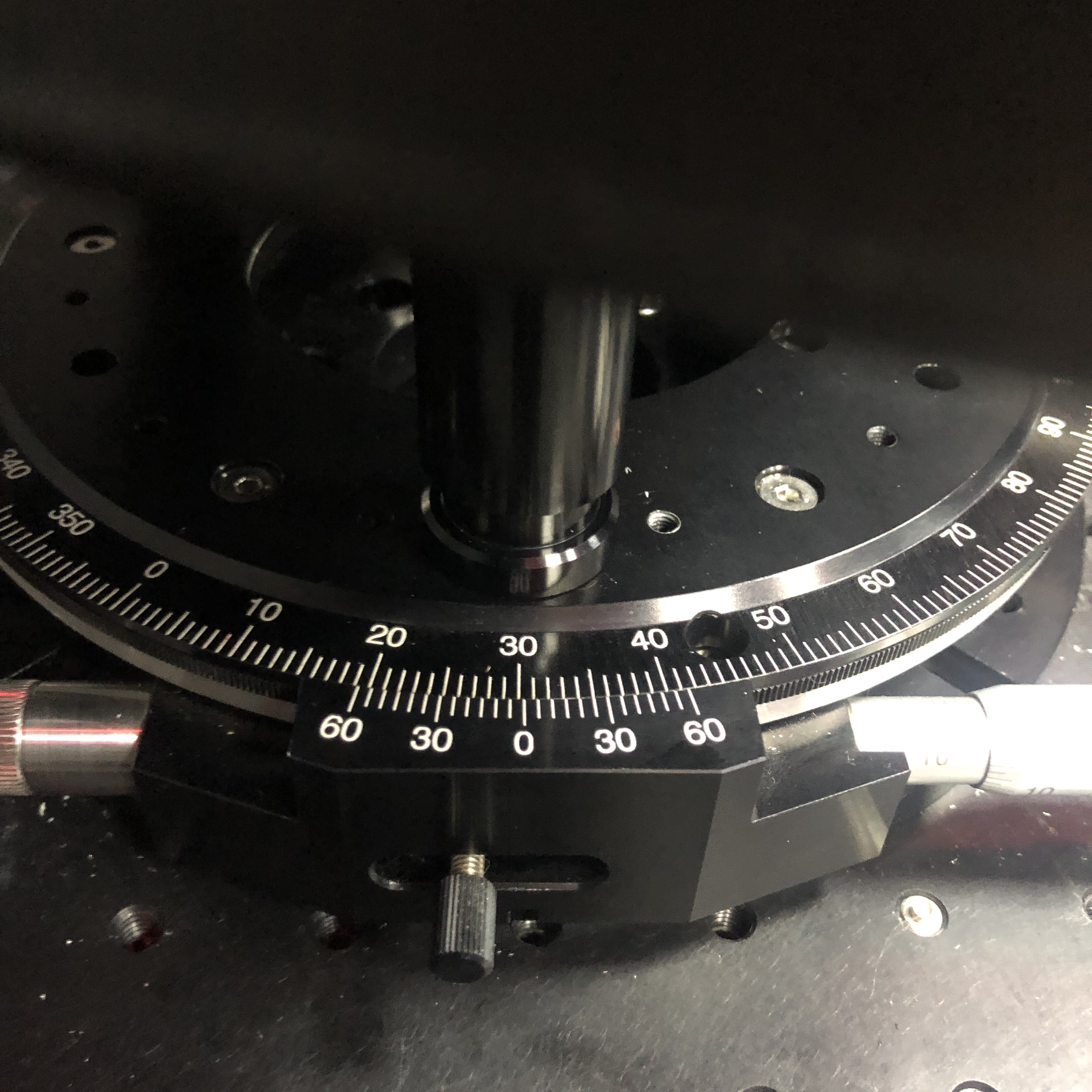}
\caption{Rotation platform.}
\label{Rotation}
\endminipage
\end{figure}

\begin{figure}[ht]
\minipage{0.49\textwidth}
\includegraphics[width=0.95\linewidth]{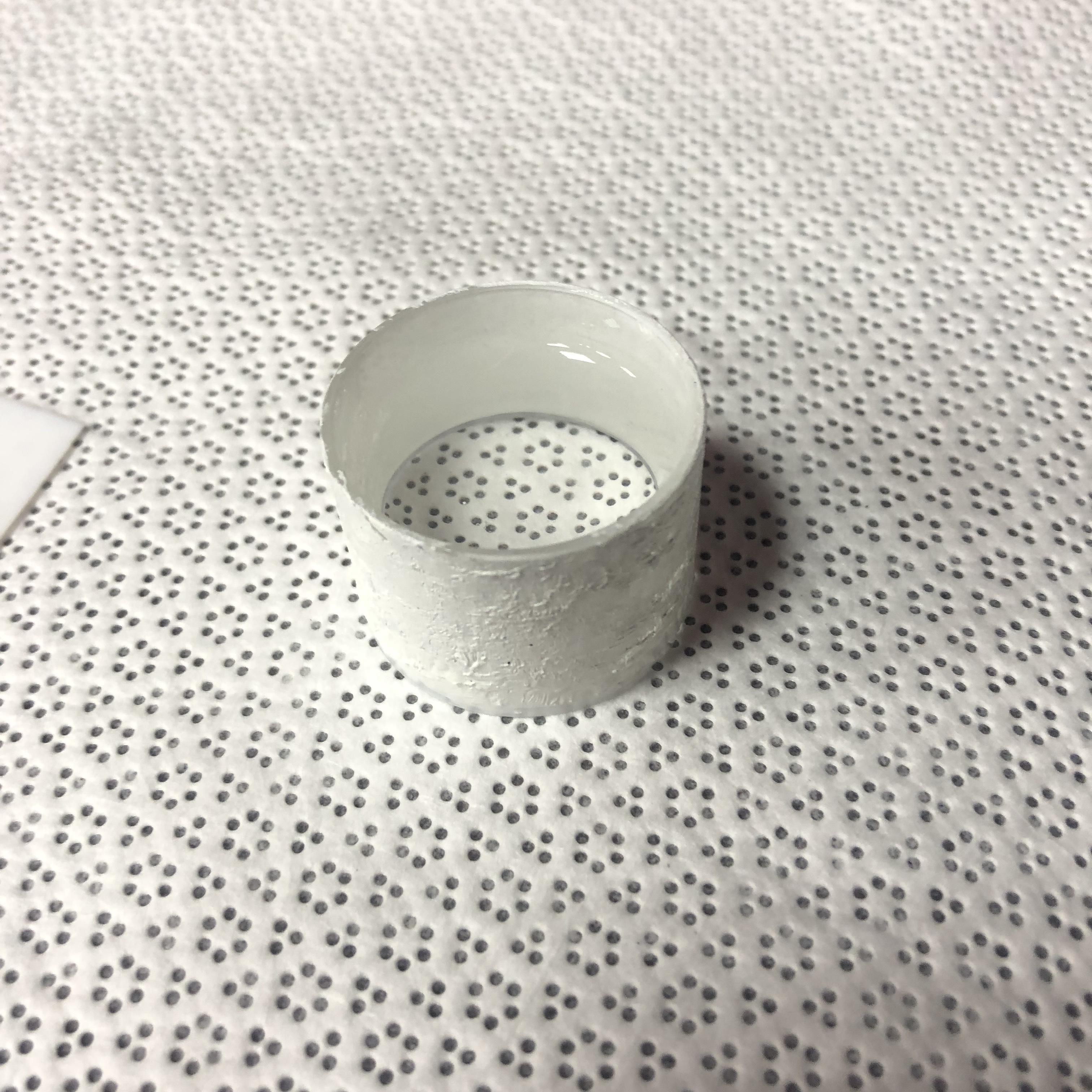}
\caption{Optical glass cuvette.}
\label{cuvette}
\endminipage\hfill
\minipage{0.49\textwidth}
\includegraphics[width=0.95\linewidth]{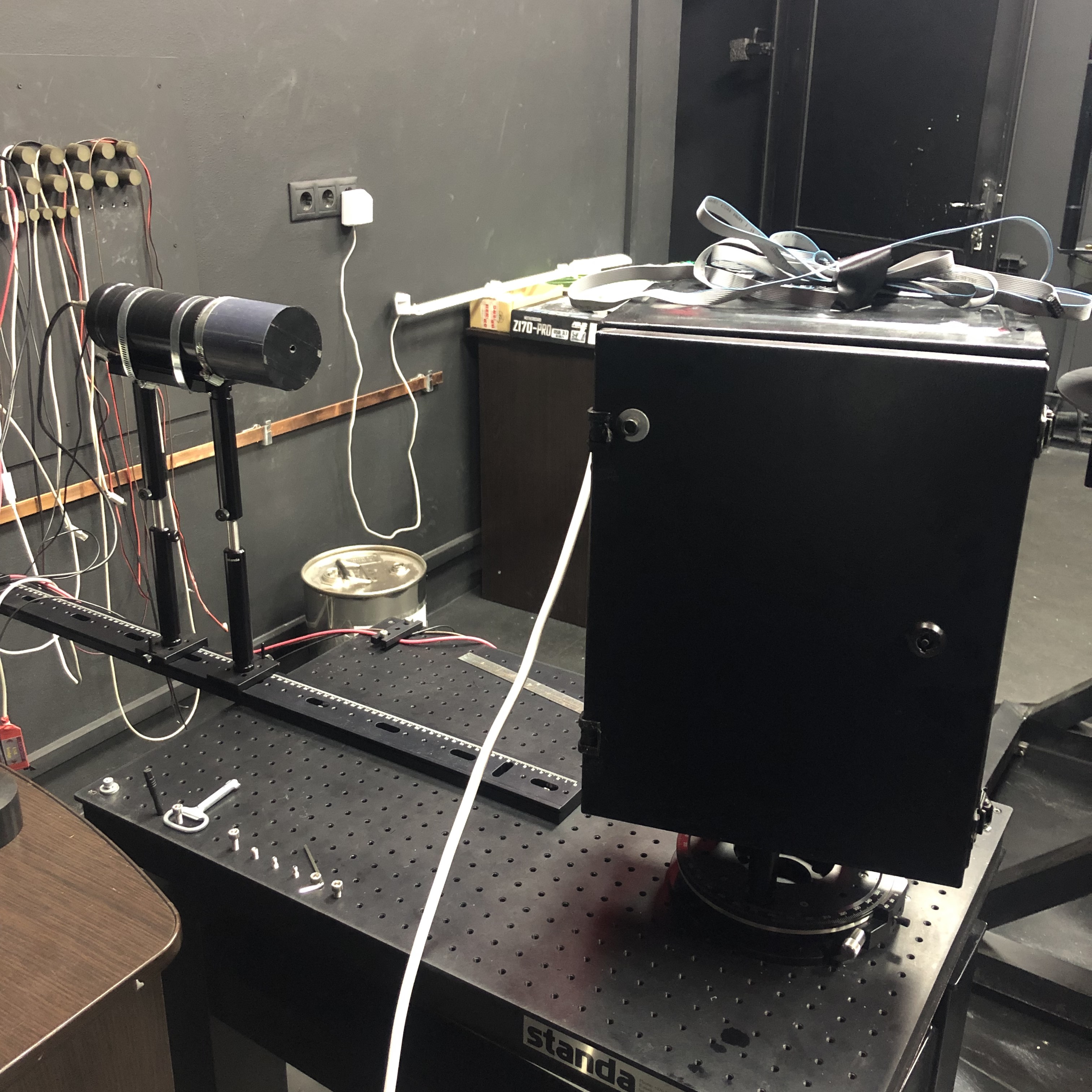}
\caption{Test stand setup.}
\label{bench}
\endminipage
\end{figure}

\begin{figure}[ht]
\begin{center}
\includegraphics[width=0.79\linewidth]{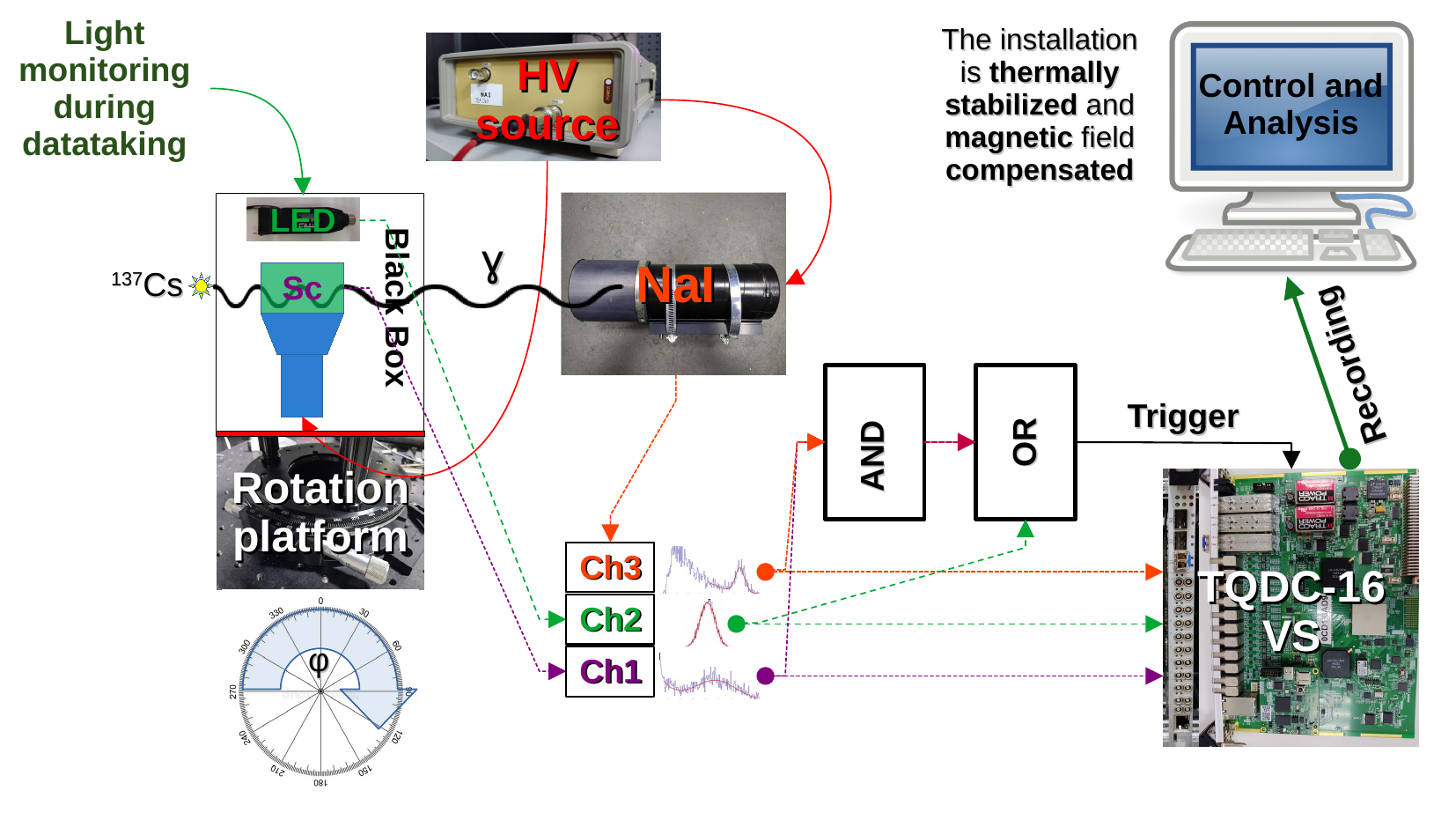}
\caption{Block diagram of the setup for Compton scattering measurements.}
\label{Compton_method}
\end{center}
\end{figure}

The Cherenkov-light measurement uses the same 3-inch Hamamatsu R12772 PMT for the liquid scintillator and a 2-inch NaI detector as the second detector. The scintillator cell -- cylindrical cuvette made of optical glass (it's $\diameter$ is 1 inch) is mounted inside a light-tight box attached to a rotation platform (see Fig.~\ref{BlackBox}-\ref{bench}). The distance between the NaI detector and the scintillator cell is 0.6 m. The setup is read out with a TQDC-16 VS digitizer. A $^{137}Cs$ source with $E_{\gamma}$ = 661.7 keV is used to produce Compton-scattered electrons with different kinetic energies (see Fig.~\ref{Compton_method}).

For each rotation angle, events in the NaI photopeak are selected. This suppresses events in which the $\gamma$ ray undergoes additional Compton scattering outside the scintillator cell before reaching the NaI detector. The scattering angle is then converted to the electron kinetic energy, and the measured scintillator response is corrected for Birks quenching.

\subsection{Compton-scattering method}

Compton $\gamma$-scattering in a liquid scintillator is described by Eq.~\ref{compton}.

\begin{equation}\label{compton}
E_{e} = \dfrac{E_{\gamma}}{1 + \dfrac{m_{e}c^{2}}{2E_{\gamma}\sin^{2}\dfrac{\theta}{2}}}    
\end{equation}

The refractive indices used for the two scintillators are $n_{NOvA} \simeq 1.47$  and $n_{LAB} \simeq 1.49$. The corresponding electron kinetic-energy thresholds are approximately (see Eq.~\ref{thresholds}) 190 keV and 178 keV, respectively. The corrected scintillator response was fitted separately below and above the threshold. The Cherenkov contribution is quantified through the relative change in the response slope at the threshold.

\begin{equation}\label{thresholds}
    E_{k, Th} \geq m \cdot \left( \frac{1}{\sqrt{1 - \frac{1}{n^{2}}}} - 1 \right)
\end{equation}

\section{Corrections and systematic effects}\label{Discrepancy}
Several instrumental effects can change the measured response independently of the scintillator physics. We therefore characterized temperature dependence, the influence of the Earth's magnetic field on the PMT, and PMT non-linearity.

\subsection{Temperature dependence}
The response of both detector channels was measured with a $^{137}$Cs source over 18–26 $^{\circ}$C. The observed variation was approximately 1–2\%, and the data-taking temperature was subsequently stabilized at 22 $^{\circ}$C.

\subsection{Magnetic field dependence}

\begin{figure}[ht]
\begin{center}
\includegraphics[width=0.7\linewidth]{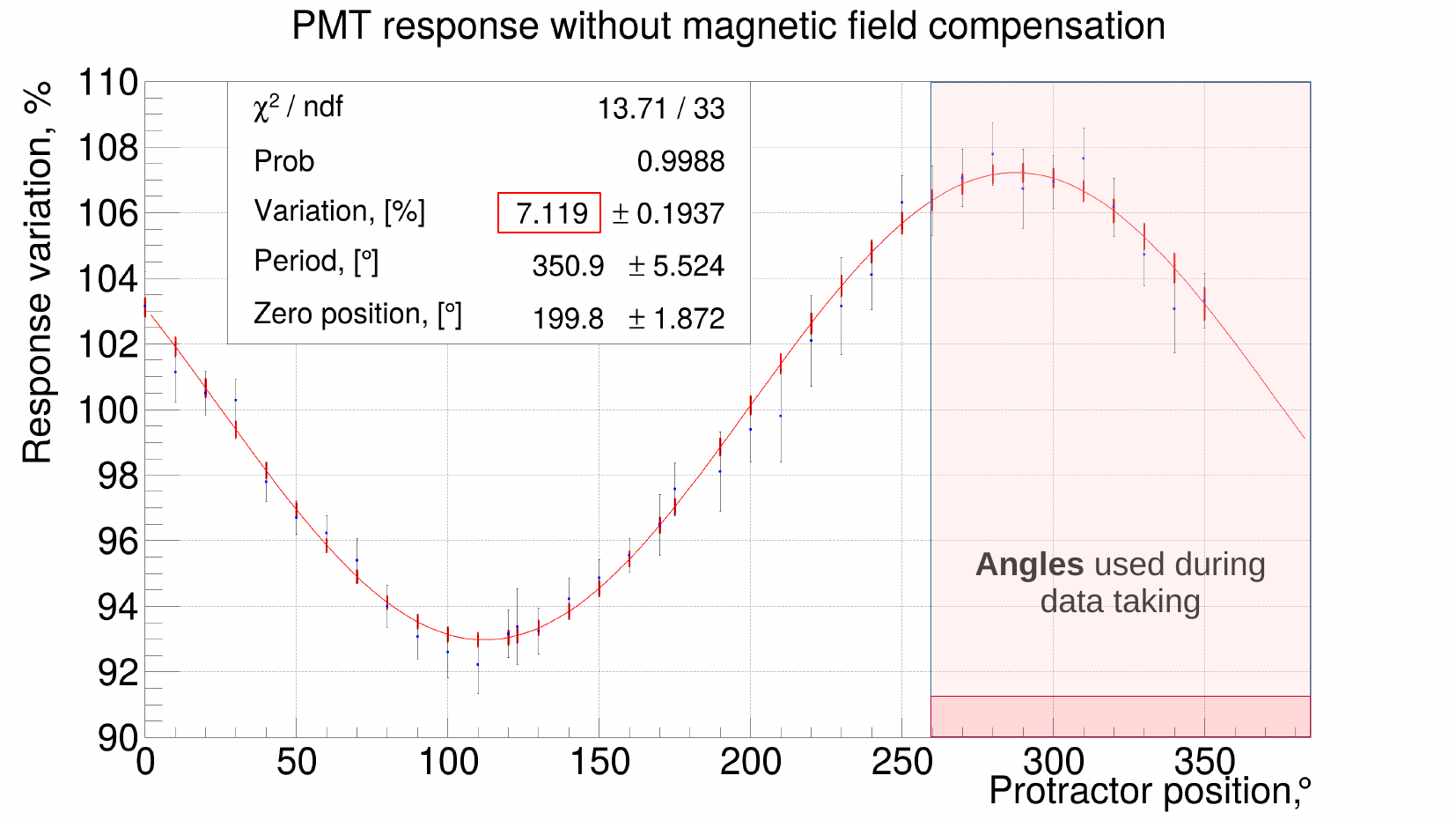}
\caption{PMT response without magnetic field compensation on $^{137}$Cs source for NOvA scintillator. $V_{PMT} = 1600V$.}
\label{NOvA_wo_comp_Cs}
\end{center}
\end{figure}

During the datataking we rotated the Black Box with liquid scintillator from $260^{\circ}$ to $360^{\circ}$ on protractor scale (see Fig.~\ref{NOvA_wo_comp_Cs}). 

The whole protractor circle ($360^{\circ}$) was tested using $^{137}$Cs gamma source. The resulting curve was fitted using \textbf{sin} function and was drawn with 1$\sigma$ band~(red lines). Fit-function parameters show $\pm 7\%$ of signal variation (see Fig.~\ref{NOvA_wo_comp_Cs}).

\subsubsection{Magnetic field compensation}
\begin{figure}[ht]
\minipage{0.49\textwidth}
\includegraphics[width=0.95\linewidth]{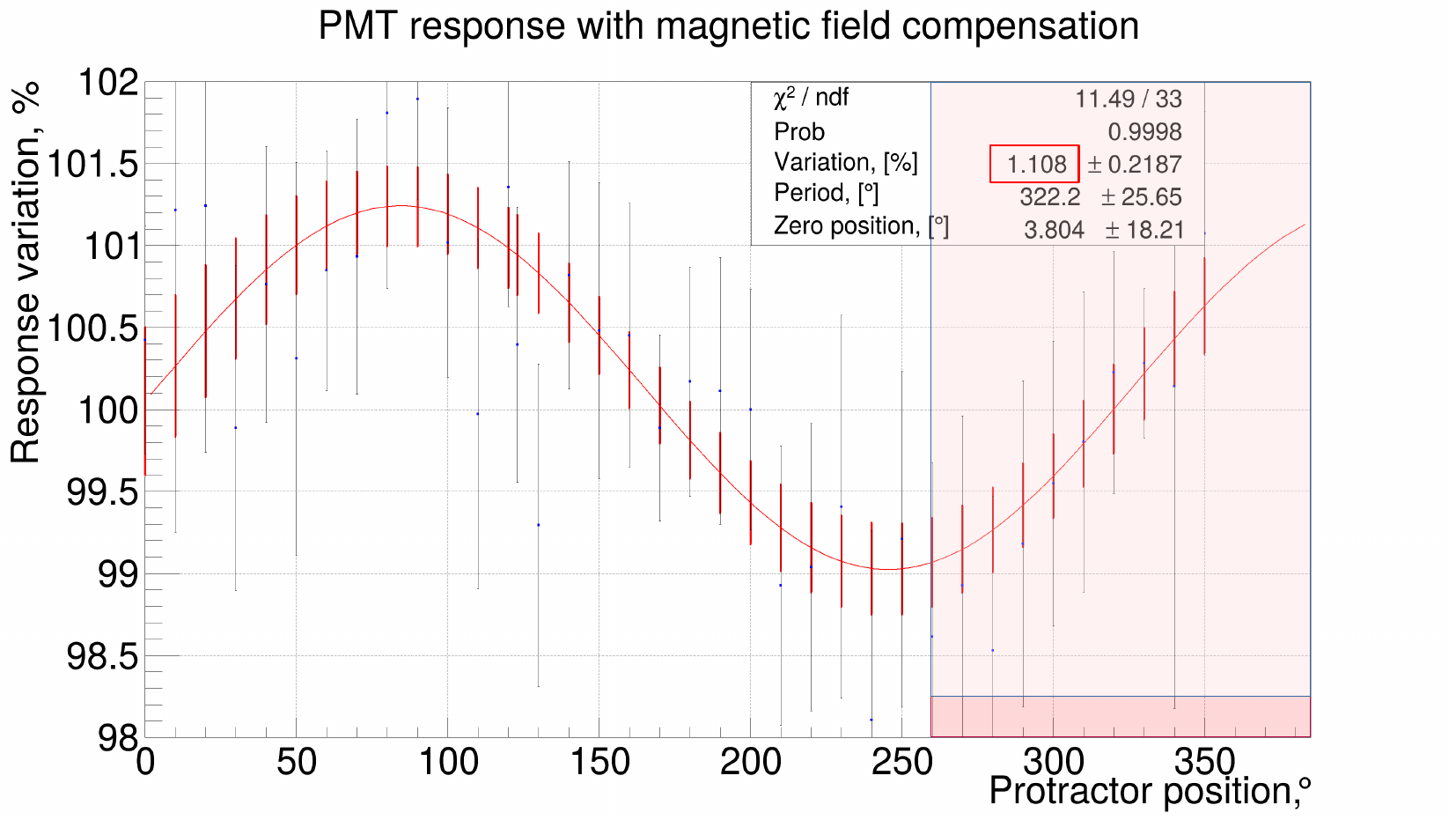}
\caption{PMT response with magnetic field compensation on $^{137}$Cs source.~$V_{PMT} = 1600V$.} 
\label{NOvA_w_comp_Cs}
\endminipage\hfill
\minipage{0.49\textwidth}
\includegraphics[width=0.95\linewidth]{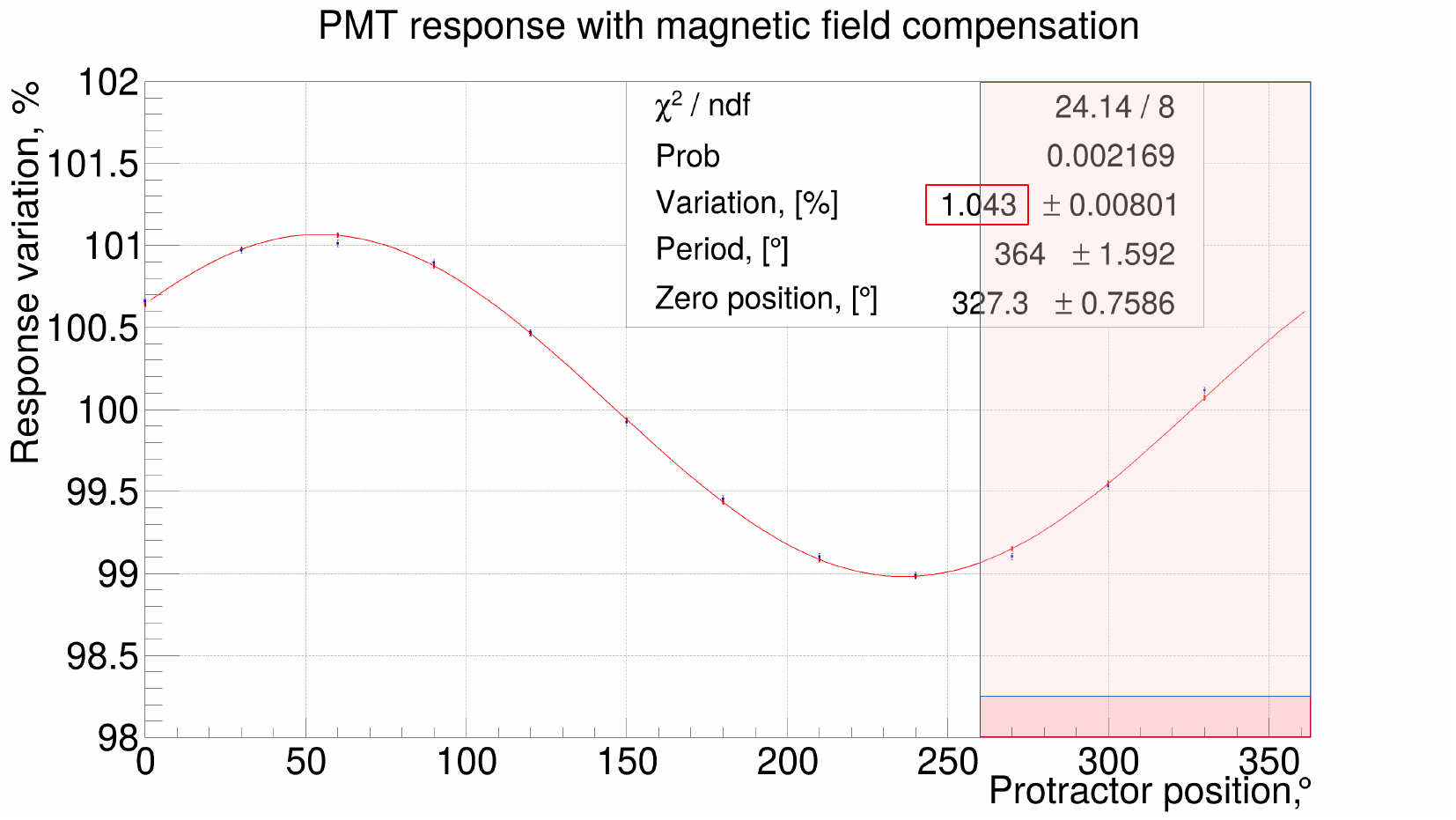}
\caption{PMT response with magnetic field compensation on LED pulse.~$V_{PMT} = 1600V$.}
\label{NOvA_w_comp_LED}
\endminipage
\end{figure}

\begin{figure}[H]
\minipage{0.49\textwidth}
\includegraphics[width=0.95\linewidth]{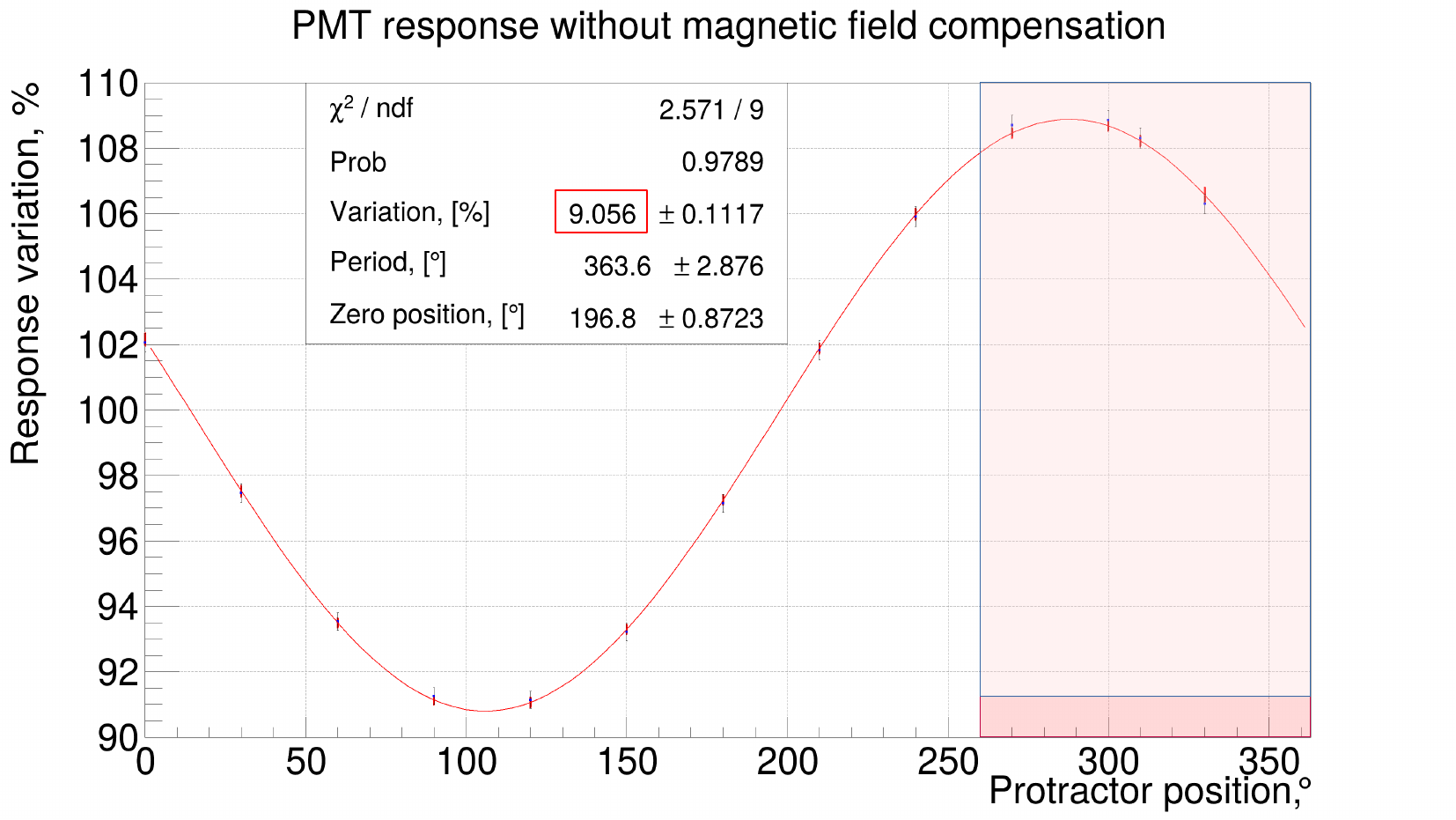}
\caption{PMT response without magnetic field compensation on LED pulse.~$V_{PMT} = 1200V$.}
\label{LAB_wo_comp_LED}
\endminipage\hfill
\minipage{0.49\textwidth}
\includegraphics[width=0.95\linewidth]{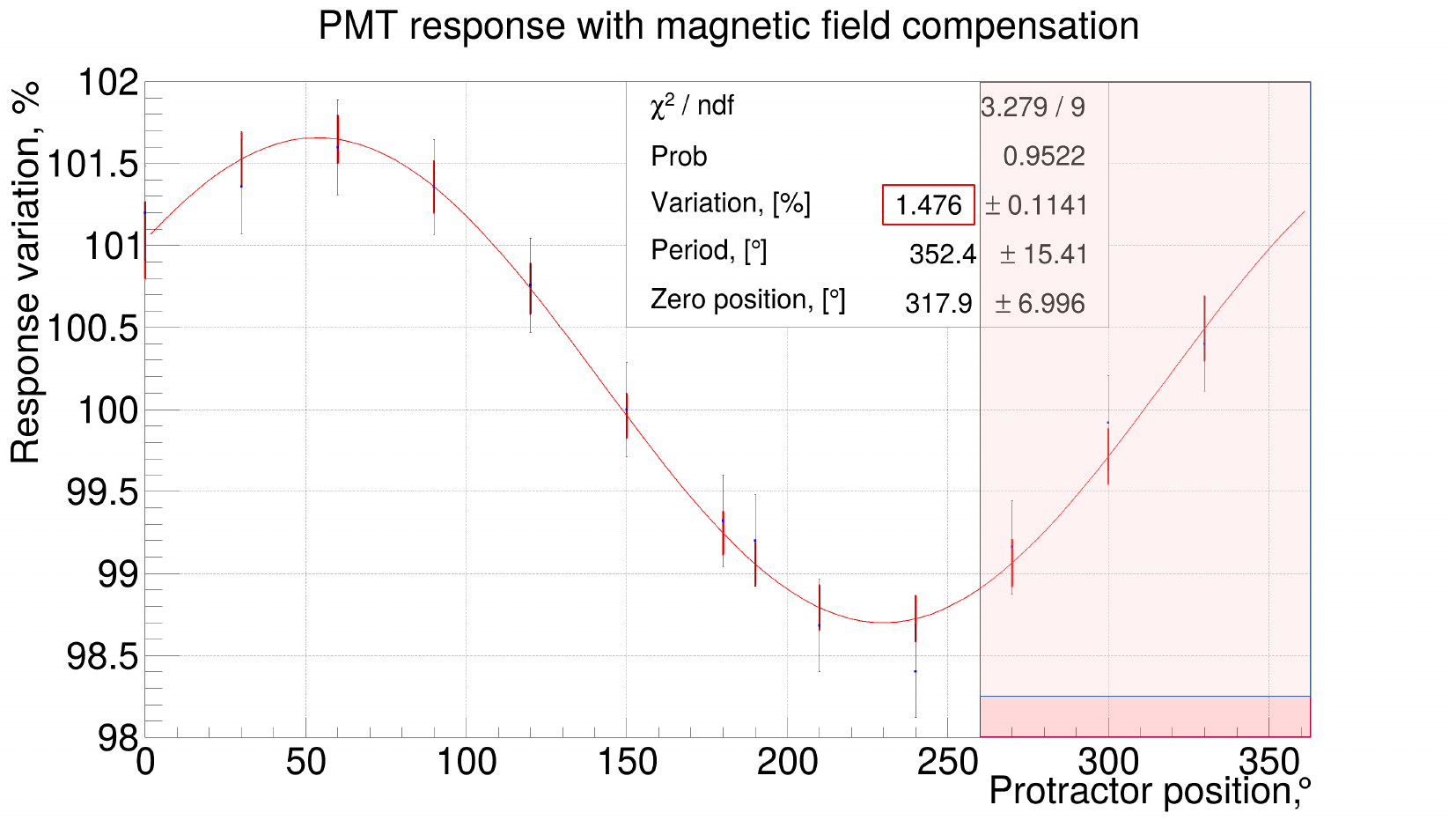}
\caption{PMT response with magnetic field compensation on LED pulse.~$V_{PMT} = 1200V$.}
\label{LAB_w_comp_LED}
\endminipage
\end{figure}

To minimize this signal discrepancy source we tried to compensate the Earth magnetic field using Helmholtz coils. The whole protractor circle ($360^{\circ}$) was again tested using $^{137}$Cs gamma source and LED for better precision and equivalence check between two initial pulses. This test was done for two PMT high voltages: ($V_{PMT} = 1600V$~in~Fig.~\ref{NOvA_w_comp_Cs},~\ref{NOvA_w_comp_LED} and $V_{PMT} = 1200V$~in~Fig.~\ref{LAB_wo_comp_LED},~\ref{LAB_w_comp_LED}). 

With compensation applied, the residual variation was reduced to approximately $\pm(1\text{--}1.5)\%$. The shift in the minimum and maximum of the fit function before and after implementing the Helmholtz coils resulted from slight overcompensation. This residual effect was accounted for in the response correction and uncertainty evaluation.

\subsection{PMT response non-linearity dependence}

During the calibration procedure (we used $^{133}$Ba, $^{22}$Na, $^{228}$Th, $^{137}$Cs $\gamma$ sources) for scintillator we suspected the \textbf{non-linearity} of PMT response starting from $V_{PMT} = 1200V$. 

We replaced $\gamma$ sources by LED with well \textbf{linear} light pulse output for precise measurement of PMT \textbf{non-linearity} effect. PMT response to LED light pulse was fitted by function~(\ref{Fit_function_LED}).

The resulting correction reaches approximately 4\% at 1200 V and 13\% at 1600 V and was applied to the scintillator response before the final fit.

\begin{equation}\label{Fit_function_LED}
    F = p_{0}~\times(1 - e^{\frac{-x}{p_{1}}})
\end{equation}

\begin{figure}[H]
\begin{center}
\includegraphics[width=0.99\linewidth]{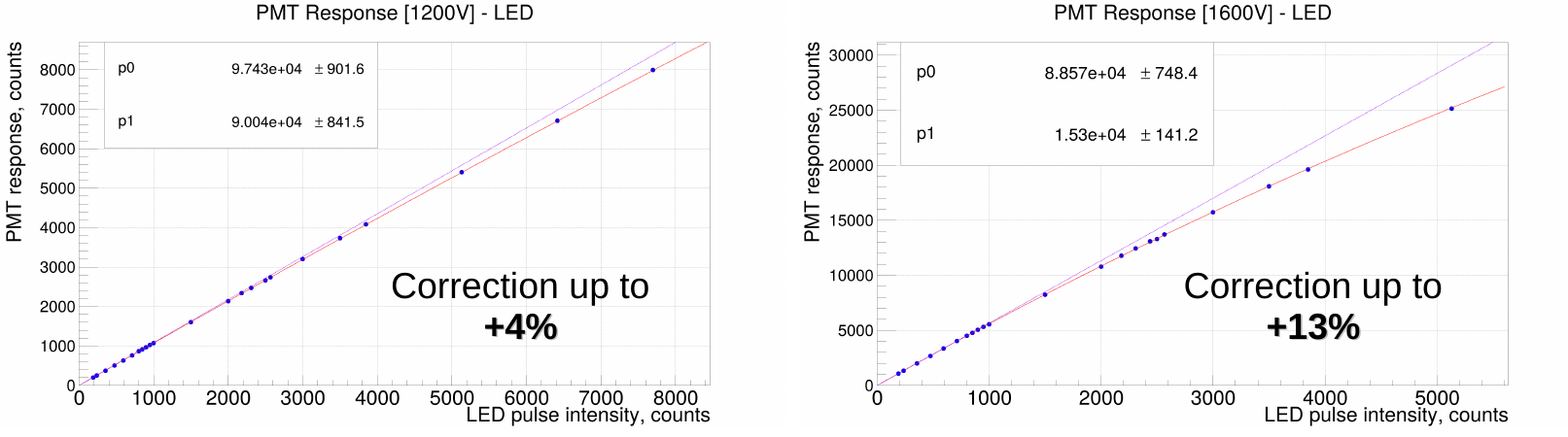}
\caption{PMT response to LED at $V_{PMT} = 1200V$ and $V_{PMT} = 1600V$. The purple dashed line shows the linear continuation constructed using the first 10 points. Errors are smaller than the marker sizes due to the very narrow signal distributions from the LED pulses.}
\label{SC_1200_1600_LED}
\end{center}
\end{figure}

\subsection{Angular offset of the rotation platform}
\begin{figure}[H]
\begin{center}
\includegraphics[width=0.6\linewidth]{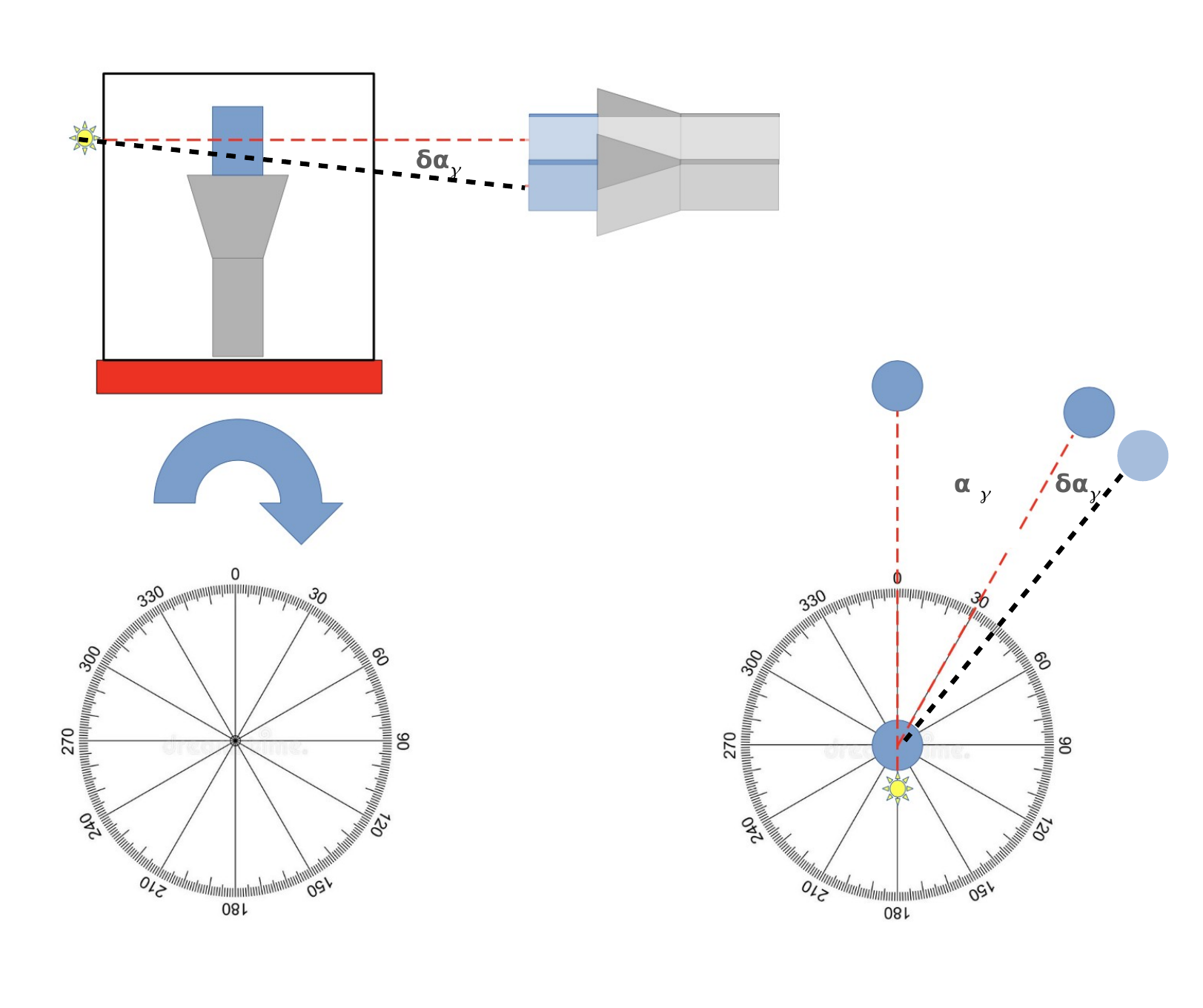}
\caption{Possible angular uncertainty.}
\label{Angular_un}
\end{center}
\end{figure}

The absolute zero of the rotation stage introduces an additional uncertainty in the Compton scattering angle and therefore in the reconstructed electron energy (see Fig.~\ref{Angular_un}). 

To determine this offset experimentally, the energy response of the NaI and scintillator detectors was measured at six nominal angles between 50° and 100° using $^{137}$Cs.

We extracted the angle between two detectors on the protractor scale and checked how well reconstructed energies matched to it. For example for 40 degrees $^{137}$Cs energy should split like 153.9 keV to scintillator cell and 507.8 keV to NaI and their sum should be exactly 661.7 keV.

\begin{figure}[H]
\minipage{0.49\textwidth}
\includegraphics[width=0.95\linewidth]{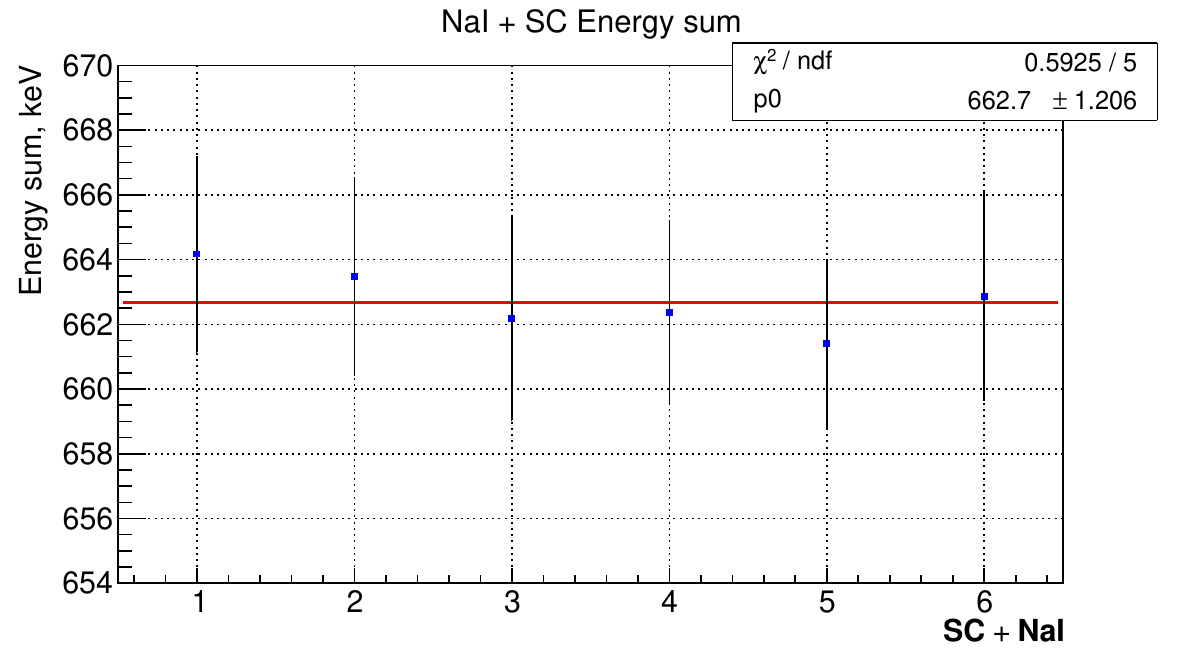}
\caption{Energy sum of two detector responses - NOvA scintillator.}
\label{Energy_sum_NOvA}
\endminipage\hfill
\minipage{0.49\textwidth}
\includegraphics[width=0.95\linewidth]{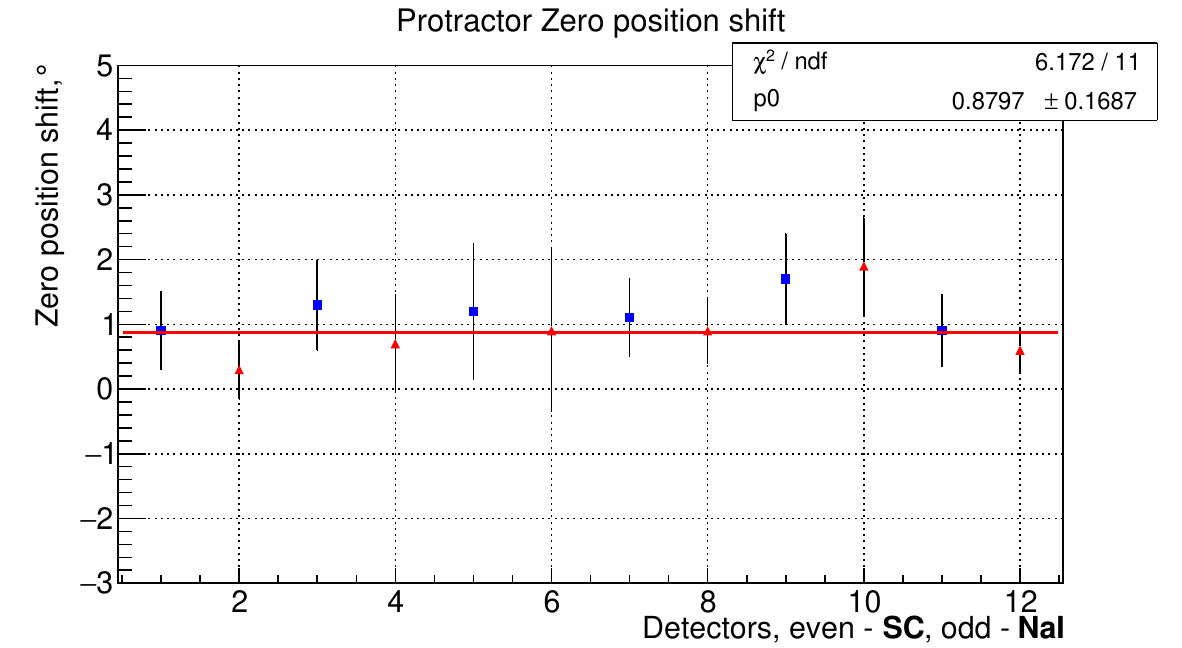}
\caption{Degrees shift. Even numbers correspond to \textbf{SC}
PMT, odd to \textbf{2 inch NaI} PMT.}
\label{Degrees_shift_NOvA}
\endminipage
\end{figure}

\begin{figure}[H]
\minipage{0.49\textwidth}
\includegraphics[width=0.95\linewidth]{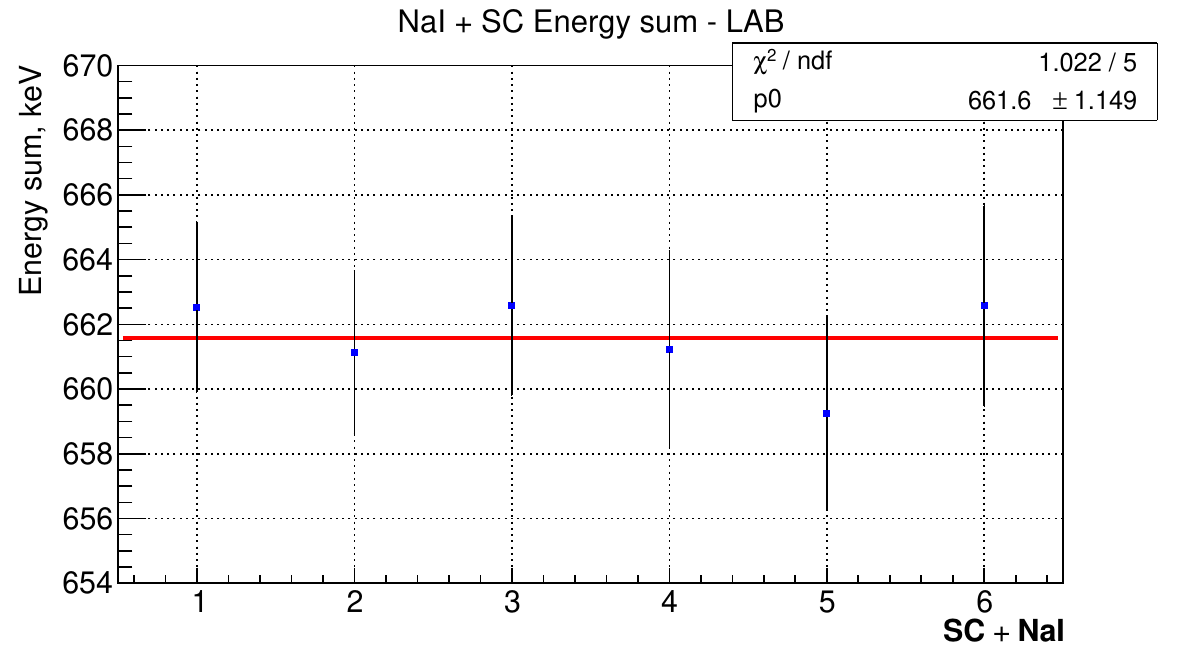}
\caption{Energy sum of two detector responses - LAB scintillator.}
\label{Energy_sum_LAB}
\endminipage\hfill
\minipage{0.49\textwidth}
\includegraphics[width=0.95\linewidth]{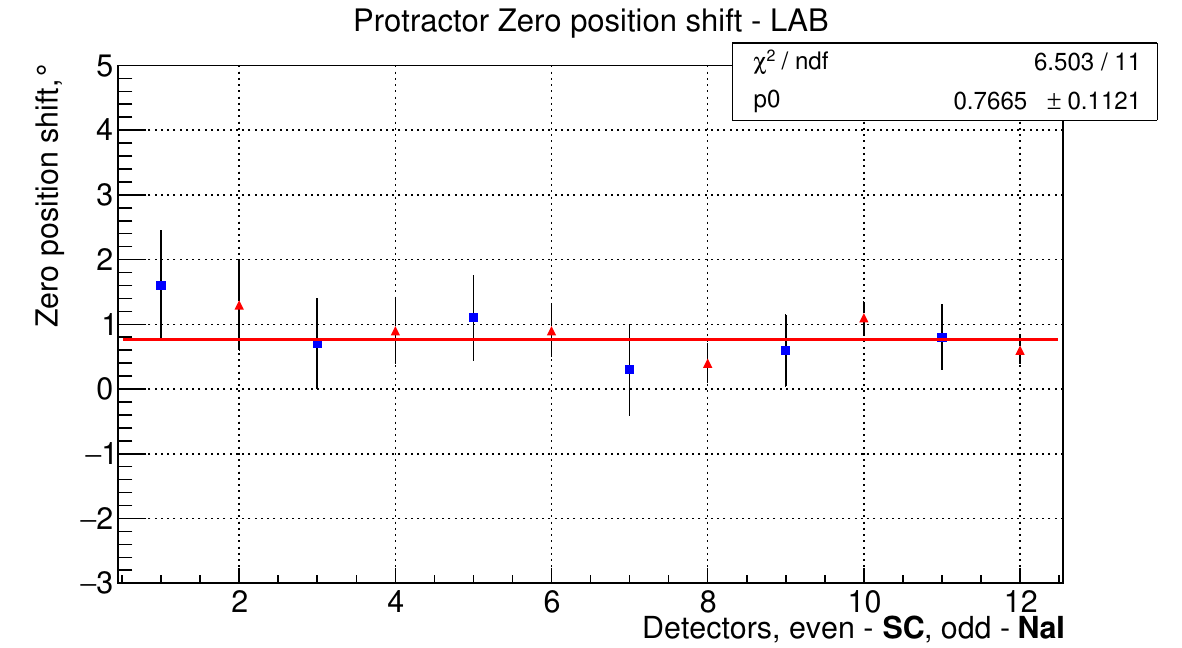}
\caption{Degrees shift. Even numbers correspond to \textbf{SC}
PMT, odd to \textbf{2 inch NaI} PMT.}
\label{Degrees_shift_LAB}
\endminipage
\end{figure}

For both scintillators, the sum of the reconstructed energies in the two detectors is consistent with the incident $^{137}$Cs energy, see Fig.~\ref{Energy_sum_NOvA} and~\ref{Energy_sum_LAB}. The fitted angular offsets are +0.88 ± 0.17° for the mineral-oil-based scintillator and +0.77 ± 0.11° for the LAB scintillator, see Fig.~\ref{Degrees_shift_NOvA} and~\ref{Degrees_shift_LAB}. These offsets were applied in the final analysis.

\section{Cherenkov radiation contribution} results\label{Result}
After applying the temperature, magnetic-field, PMT non-linearity, and angular corrections, the corrected scintillator response was fitted as a function of recoil-electron kinetic energy. The Cherenkov threshold was fixed to the corresponding theoretical value: 190 keV for the mineral-oil-based scintillator and 178 keV for LAB.

\begin{figure}[H]
\minipage{0.49\textwidth}
\includegraphics[width=0.95\linewidth]{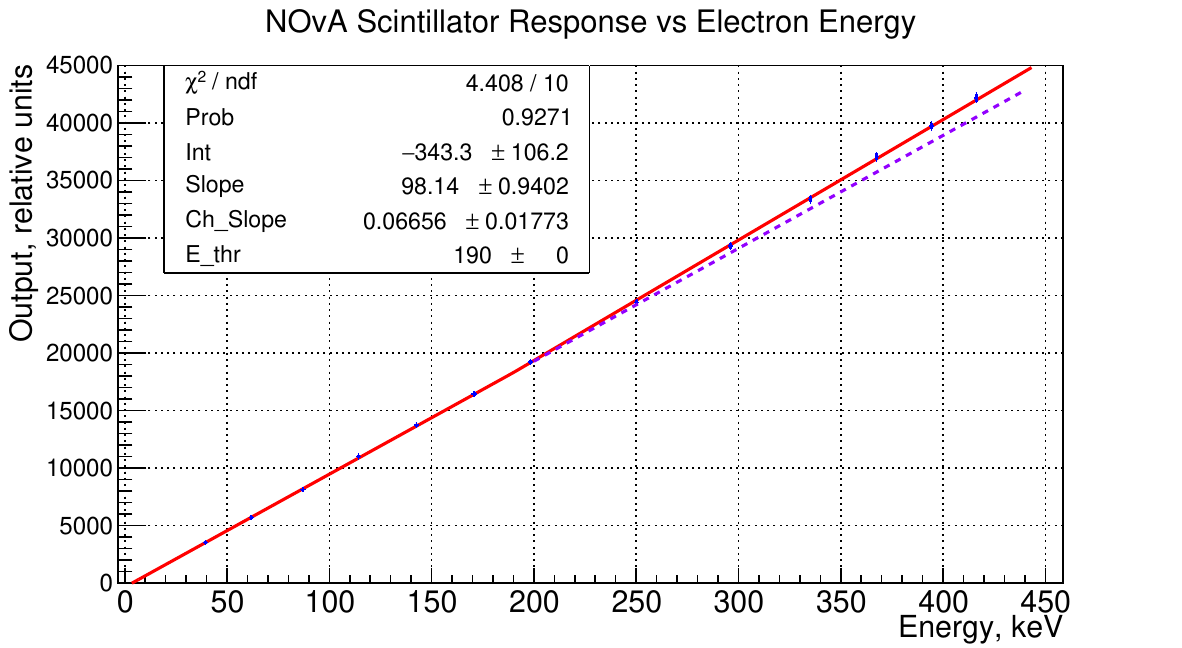}
\caption{NOvA response. $V_{PMT}$ = 1600V.}
\label{NOvA_shifted}
\endminipage\hfill
\minipage{0.49\textwidth}
\includegraphics[width=0.95\linewidth]{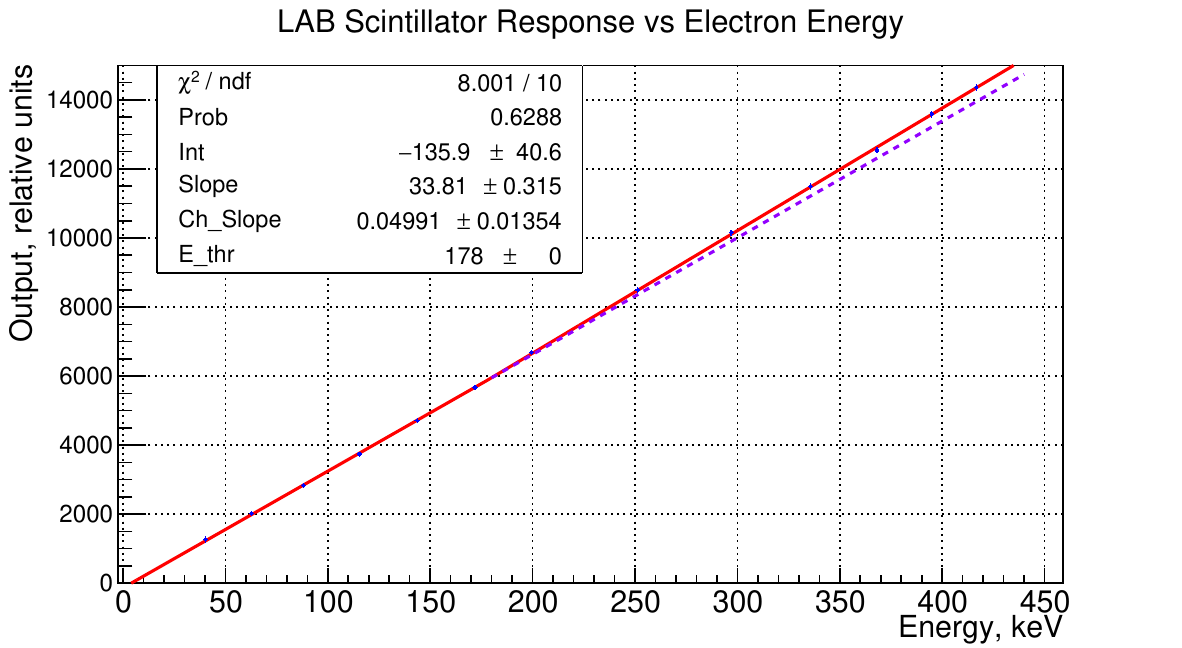}
\caption{LAB response. $V_{PMT}$ = 1200V.}
\label{LAB_shifted}
\endminipage
\end{figure}

The relative change in slope over the Cherenkov threshold is (6.7 ± 1.8)\% for the mineral-oil-based scintillator and (5.0 ± 1.4)\% for the LAB scintillator (see Fig.~\ref{NOvA_shifted} and~\ref{LAB_shifted}). The purple dashed line shows the linear continuation constructed using the slope before the Cherenkov threshold. The LAB result is consistent with previously published measurements and models~\cite{First_LAB_article, German_LAB_article}.

\section{Conclusion}\label{sec_concl}
We measured two important components of the non-linear light response of liquid scintillators: proton quenching described by Birks' law and the contribution of Cherenkov radiation to the electron response.

For recoil protons with kinetic energies of approximately 1–6 MeV, the Birks constants obtained after numerical integration and chemical-composition correction are (0.80 ± 0.03) × $10^{-2}$ g/(MeV·cm²) for the LAB scintillator and (1.13 ± 0.04) × $10^{-2}$ g/(MeV·cm²) for the mineral-oil-based scintillator. The LAB result is consistent with the published value used as an external reference. The mineral-oil-based result is also consistent with an independent analysis based on the NOvA simulation chain.

The Cherenkov contribution was studied using Compton-scattered electrons across the Cherenkov threshold. Instrumental corrections for temperature, magnetic field, PMT non-linearity, and the angular offset of the rotation platform were measured and applied. The resulting slope changes are (6.7 ± 1.8)\% for the mineral-oil-based scintillator and (5.0 ± 1.4)\% for the LAB scintillator. 

\section*{Acknowledgements}

We very appreciate the technical support during the liquid scintillator measurements by our JINR colleagues from the Scientific and Experimental Department of Nuclear Spectroscopy and Radiochemistry, Dzhelepov Laboratory of Nuclear Problems:  \fbox{V.G.~Egorov}, I.B.~Nemchonok, S.V.~Kazartsev and \fbox{V.B.~Brudanin}.

\section*{Author contributions}

A. Antoshkin: Conceptualization, Methodology, Software, Data curation, Formal analysis, Writing – original draft; N. Anfimov: Data curation, Conceptualization, Methodology, Formal analysis; O. Samoylov: Formal analysis; A. Sotnikov: Formal analysis.



\section*{Conflicts of Interest}

The authors declare no conflicts of interest.

\section*{Additional Information}
During the preparation of this manuscript, the authors used  OpenAI's GPT for language editing, improvement of text structure, and stylistic revision. All scientific content, experimental results, data analysis, and conclusions were entirely produced and verified by the authors. The AI-assisted text was thoroughly reviewed and edited by the authors, who take full responsibility for the content of the article.

\bibliographystyle{nsr}
\bibliography{sample}



\end{document}